\documentclass[%
 reprint,
superscriptaddress,
nofootinbib,
 amsmath,amssymb,
 aps,
 prd,
]{revtex4-2}

\usepackage{graphicx}
\usepackage{dcolumn}
\usepackage{bm}
\usepackage[normalem]{ulem}
\usepackage{xcolor} 
\usepackage{amsmath}
\usepackage{aas_macros}
\usepackage{hyperref} 
\definecolor{linkcolor}{RGB}{29, 132, 181} 
\hypersetup{
    unicode, 
    colorlinks=true,
    linkcolor=linkcolor,
    citecolor=linkcolor,
    filecolor=linkcolor,
    urlcolor=linkcolor,
}
\usepackage{color,colortbl}

\begin{document}

\preprint{APS/123-QED}

\title{Cosmic filament evolution on gigaparsec scales: the view from \textsc{AbacusSummit}}

\author{Wendy F. Wallace}
\thanks{}
\email{wendy.wallace@uni-hamburg.de}
\author{Luisa Lucie-Smith}%
\thanks{}
\email{luisa.lucie-smith@uni-hamburg.de}
\affiliation{Hamburger Sternwarte, Universität Hamburg, Gojenbergsweg 112, 21029 Hamburg, Germany} 
\author{Daniela Galárraga-Espinosa}
\thanks{}
\email{daniela.galarraga@ipmu.jp}
\affiliation{Kavli IPMU (WPI), UTIAS, The University of Tokyo, Kashiwa, Chiba 277-8583, Japan}%
\affiliation{Center for Data-Driven Discovery, Kavli IPMU (WPI), UTIAS, The University of Tokyo, Kashiwa, Chiba 277-8583, Japan}


\date{\today}

\begin{abstract}

Cosmic filaments are challenging to identify and robustly characterize across cosmic time, thus limiting our ability to explore their potential as cosmological probes. Here, we characterize filament evolution in a $\Lambda$CDM universe between $z=2.5$ and $z=0.2$ using the (2~cGpc/$h$)$^3$  \textsc{AbacusSummit} simulation, building the largest filament catalog to date.
We identify filaments with the topological finder \texttt{DisPerSE}, using mass-weighted halos as tracers of the underlying matter distribution. 
We focus on the redshift evolution of filament length, linear mass density and connected halo mass. We find that the longest and rarest filaments have lengths $\sim$ 300~cMpc/$h$, and studying these requires a volume of at least (1~cGpc/$h$)$^3$. 
The abundance of filaments shorter than 100~cMpc/$h$ changes minimally ($<$0.2 dex) over time, compared to that of longer filaments which evolves more significantly: it first increases from $z=2.5$ to $1.4$, remains relatively stable until $z=0.5$, and then decreases towards lower $z$.
We find that linear mass density $\Lambda$, is a more powerful discriminator of filament diversity than the more commonly used measure of length. The filament linear mass density estimated from halos alone closely tracks that from the total matter, which makes it promising for observational studies.
We find that filaments and their connected halos co-evolve: $\Lambda$ is strongly correlated with halo mass, following a universal relation across redshifts, with high-$\Lambda$ filaments connected to more massive halos. This work sets the foundation for cosmological studies of filaments. 

\end{abstract}


\maketitle


\section{\label{sec:intro}Introduction}
Matter in the Universe is organized into structures known as nodes, filaments, walls, and voids, or collectively: the cosmic web \citep{Bond1996}. This large scale structure (LSS) emerges from anisotropies in the primordial density field, which subsequently undergoes gravitational collapse \citep{Zeldovich1970}. 
For example, the nature of the primordial density field fluctuations, presence of massive neutrinos, and dark energy (DE), are all factors that influence the evolution and growth of the LSS. Observing and understanding the evolution of the LSS is therefore a primary goal in cosmology.

Studies have shown that complimentary information from each of the separate cosmic web components – halos, filaments, walls and voids – improves cosmological constraints over single component use, and critically over an approach that uses the total power spectrum \citep{Bonnaire2022, Bonnaire2023, Sunseri2025}. This reinforces the idea that the LSS is rich with cosmological information, motivating the study and characterization of the individual components of the cosmic web. 

A large fraction of the matter in the Universe resides today within cosmic filaments
\citep[e.g.][]{Cautun2014, GaneshaiahVeena2019}, making these structures promising candidates for use as cosmological probes. Filaments are multi-scale structures \citep{AragonCalvo2010}, but in this work we focus on the most prominent cosmic filaments. These have been found to span from a few Mpcs to several tens of Mpcs in length \cite[e.g.][]{Cautun2014,Tanimura2020,Wu2025,GalarragaEspinosa2024}, and connect the massive nodes of the web. However, the dependence of cosmic filament properties and their evolution on the underlying cosmological parameters remains relatively unexplored, with only a few studies thus far investigating their potential as cosmological probes \cite[e.g.][]{Ho2018,Boldrini2025, Wu2025}. 

As we enter the era of precision cosmology, surveys from the Nancy Grace Roman Telescope \citep{Roman2025}, Dark Energy Spectroscopic Instrument (DESI) \citep{DESI2016}, Euclid \citep{Euclid2025}, Vera Rubin Observatory \citep{LSST2019}, 4m Multi-Object Spectroscopic Telescope (4MOST) \citep{4MOST}, Subaru Prime Focus Spectrograph \citep{Takada2014}, and SPHEREx \citep{SPHEREx}, will obtain data that covers both wider and deeper fields than ever before. This will improve filament statistics and our ability to resolve these structures at higher redshifts. In anticipation of these data releases, it is crucial to characterize filaments in the context of the expected survey capabilities, which requires the analysis of large-scale cosmological simulations.

Considerable effort has been devoted to studying the statistical properties of cosmic filaments.
Properties such as lengths, widths and densities have been investigated in both simulations \citep[e.g.][]{Cautun2014,Lu2024,Zhu2024,Wang2024,GalarragaEspinosa2024,Wu2025,Yang2025,Jhee2026,Singh2026} and observations \citep[e.g.][]{Temple2014,Malavasi2017,Tanimura2020}.
Some studies focus on the evolution of filaments across different redshifts~\citep[e.g.][]{GalarragaEspinosa2024, Xu2026, Wu2025}, studying their averaged global properties, while others work at fixed redshift and investigate differing filament populations~\citep{GalarragaEspinosa2020,GalarragaEspinosa2021, GalarragaEspinosa2022,Zhang2024}. 

Despite previous work, a consistent characterization of filaments remains challenging due to the lack of a theoretical formation model and difficulties in defining them from the data.
On top of this, filament finding is a complex process and requires many different choices such as the tracer type, the identification algorithm and the definition of properties. For example, \cite{Zakharova2023} show that many dark matter filaments are missed when traced by galaxies, and \cite{Libeskind2018} find that while different cosmic-web finders largely agree on how the matter is distributed across the web components, there exists a substantial diversity of properties between finders. In both observations and simulations, interpreting and comparing results in a cosmological context is difficult given the complexities inherent to the filament finding pipeline.

In this work, we aim to characterize filaments and study their evolution to enable their use as cosmic probes. To achieve this, we extract filaments from the \textsc{AbacusSummit} simulation \citep{ABACUSSUMMIT,Garrison2021} and study their properties at six different redshifts from $z=0.2$ to $2.5$. The simulation covers a box size of 2 comoving-gigaparsecs per $h$ (cGpc/$h$), which we leverage to characterize the longest and rarest filaments with sufficient statistics. We build and validate our filament catalog through a series of methodological tests and calibration metrics, aiming to ensure that the resulting sample is both physically meaningful and topologically robust. We assess the impact of simulation volume on our filament sample and focus on the evolution of filament length, linear mass density and node halo mass. In particular, we frame property correlations in the context of filament-halo co-evolution, and propose a universal relationship describing the link between linear mass density and node halo mass. To our knowledge, this work constitutes the largest filament study in the literature to date, and provides a foundation for characterizing cosmic filament properties in a cosmological context.

This paper is structured as follows. In Sec.~\ref{sec:data_methods} we provide details of the simulation data and our filament finder. In Sec.~\ref{sec:build} we explain our method for building the filament catalogue, starting from a discrete set of tracers, including calibration and validation steps. Results for filament length are shown in Sec.~\ref{sec:length}, for filament width and linear mass density in Sec.~\ref{sec:mass}, and the relationships between filament properties are shown in Sec.~\ref{sec:relations}. We discuss interpretations of results, comparisons to other work and future outlooks in Sec.~\ref{sec:discuss} and conclude in Sec.~\ref{sec:conc}

\section{\label{sec:data_methods}Data and methods}
\subsection{\label{subsec:abacus}AbacusSummit data}
To study the formation and evolution of cosmic filaments across Gpc scales, we use the \textsc{AbacusSummit} suite \citep{ABACUSSUMMIT, Garrison2021}, a set of $N$-body cosmological simulations designed to support the DESI survey. The suite has high resolution products for robust filament extraction, multiple redshifts to map filament evolution, and varying cosmologies to probe the sensitivity of filaments to the initial conditions. 
In this work, we build our framework around the first base simulation box (\texttt{AbacusSummit\_base\_c000\_ph000}). This box adopts a \textit{Planck} $\Lambda$CDM cosmology \citep{Planck2018}, and evolves $6912^3$ particles with a mass resolution of $2.1\times10^9~\rm{\rm{M}_\odot}$/$h$ in a volume of (2~cGpc/$h$)$^3$. We extract and characterize filaments at redshifts $z= 0.2,0.5,1.1,1.4,2.0$ and $2.5$ as we additionally have field particle data available at these snapshots (i.e., data for particles not assigned to a halo). The resulting filament catalog covers a greater volume than previous studies \citep[e.g.][]{Singh2026,GalarragaEspinosa2024,Wu2025,Wang2024,Cautun2014}, providing stronger statistical power for characterizing filaments on a global scale. 

We also make use of the \textsc{AbacusSummit} halo catalogs, which are constructed using the halo finder, \texttt{compaSO} \citep{COMPASO}: the COMPetitively Assigning Spherical Overdensity algorithm. This method differs from standard spherical overdensity (SO) algorithms as particles in the outer 20\% of each halo radius remain eligible to become the center of a new halo. Particles within overlapping halo radii are then competitively assigned. The competitive assignment algorithm is designed to prevent two objects being mistakenly classed as one, which is a common problem in friends-of-friends (FoF) algorithms where halos can be artificially linked by a tenuous bridge of particles. Compared to a phase-space based halo finder like \texttt{ROCKSTAR} \citep{ROCKSTAR}, \texttt{compaSO} tends to under-(over-)estimate the number of high(low) mass halos due to more readily splitting larger halos \citep{COMPASO,Maleubre2024}. 

We use the halos from the cleaned versions of the halo catalogs as they show good agreement with \texttt{ROCKSTAR} when comparing clustering and other derived statistics, although we note a relative deficiency of the most massive halos may still be present up to $\sim$ 25\% (e.g.~see Fig. 7 in Ref.~\cite{COMPASO}) due to differences in halo definitions. In our analysis, we use properties relative to the center of mass of the largest subhalo as recommended in Ref.~\cite{COMPASO}.

\subsection{\label{subsec:disperse}Filament extraction with DisPerSE}

We employ the Discrete Persistent Structure Extractor (\texttt{DisPerSE}) \citep{Disperse1,Disperse2,DISPERSE_code} which is one of the most widely used filament finders due to its grounding in the mathematical framework of topological analysis, and its suitability for use with galaxy survey data. When starting from a discrete set of tracers, in our case halos, there are four main steps for creating a filament catalog, corresponding to four functions in \texttt{DisPerSE}. Table~\ref{tab:disperse_params} provides a summary of these four steps including the keywords used for filament extraction. In the following we briefly explain the methodology behind each of them.

The first step is the computation of the 3D Delaunay tessellation field (DTFE~\cite{Schaap2000,Schaap2007_DTFE}),  which allows one to go directly from the 3D tracer coordinates to a continuous estimate of the density field. By default, the DTFE assigns the same relative importance weighting, $m$, to each tracer $i$, via a density estimate as
\begin{equation}
    \rho(x_i)=\frac{m(1+D)}{W_{\rm{Vor},\it{i}}}
    \label{DTFE_density_estimate}
\end{equation}
where the denominator, $W_{\rm{Vor},\it{i}}$, is the volume of the contiguous Voronoi cell and $D=3$ is the spatial dimension. This volume is equivalent to the sum of all volumes $V_{\rm{Del}}$ of the $J$ Delaunay tetrahedra that share a vertex at tracer point $i$ such that
\begin{equation}
    W_{\rm{Vor},\it{i}}= \sum^J_{j=1} V_{\rm{Del},\it{j}} .
\end{equation}
This tells us that smaller cell volumes, corresponding to higher tracer number densities, equate to higher density estimates \citep{Schaap2007_DTFE}. The greater the number of tracers there are in total, the greater the number of local density maxima are identified, which leads to more identified filaments. This means that the total number density of tracers used sets the scale of the filaments recovered in the simulation. We discuss our tracer selection in more detail in Sec.~\ref{subsec:tracer_select}. 

After tessellating, we use the \texttt{netconv} function to smooth once over the density field values at the vertices in the tessellation to help reduce the impact of shot noise. We then compute the Morse-Smale complex of the density field, using the \texttt{mse} function,  which yields sets of critical points (CPs) – defined as any point where the field has a null gradient. 
We compare the density ratios of all CP pairs defining the topology against the level expected from Poisson noise, which can generate spurious large-scale structures.
In \texttt{DisPerSE}, these noise-induced filaments are removed by applying a persistence threshold, $P$, expressed in units of Gaussian standard deviations ($\sigma$). This threshold determines the statistical significance required for a topological structure to be retained. 
During the computation of the Morse-Smale complex, we therefore discard CP pairs that have a density ratio below the specified persistence threshold.
This threshold must be chosen sensibly as the resulting skeleton is sensitive to its value. We present the method used for persistence calibration in Sec.~\ref{subsec:persistence}. 

A filament is defined by a set of sampling points, as output by  \texttt{DisPerSE}, linking a CP maxima (CPmax) to a saddle point\footnote{Throughout this paper, we implicitly refer to filament type saddle points with a critical index of 2, as opposed to wall type saddle points with critical index of 1 \citep{Disperse1}.}. The coordinates of the filament sampling points correspond to the halo positions from the input distribution. The final step uses the \texttt{skelconv} function to smooth once over the sampling points of each filament in the skeleton to remove unphysical sharp turns, and output it for further post-processing\footnote{\raggedright To read the output, we use: \href{https://github.com/EGaraldi/disperse_output_reader}{github.com/EGaraldi/disperse\_output\_reader}}. 
The exact commands and flags we use at each of the four steps are shown in Tab.~\ref{tab:disperse_params}.

\begin{table}
    \centering
    \begin{tabular}{|c|c|}\hline
         delaunay\_3D&  -periodic -btype periodic\\\hline
         netconv& 
    -smoothData field\_value 1\\\hline
 mse&-nsig $P$ -forceLoops -upSkl\\\hline
 skelconv&-smooth 1 -to NDskl\_ascii\\ \hline
 \end{tabular}
    \caption{The four steps to go from a set of discrete tracers to a filament catalog using \texttt{DisPerSE}. Left column shows the program name and right column shows the exact flags we use.}
    \label{tab:disperse_params}
\end{table}

\section{\label{sec:build}Building a filament catalog}
The identification of cosmic filaments with \texttt{DisPerSE} involves several steps. First, we select the tracer population used to reconstruct the underlying density field. We then calibrate the persistence threshold and select a value to use for filament identification at each redshift. The resulting filament skeletons are subsequently cleaned to remove unphysical artifacts, such as zero-length filaments, and subjected to a series of checks to verify their alignment with the mass density field. We describe each of these steps in detail below.

\subsection{\label{subsec:tracer_select}Tracer selection}
\begin{figure*}
\centering
    \includegraphics[width=\textwidth]{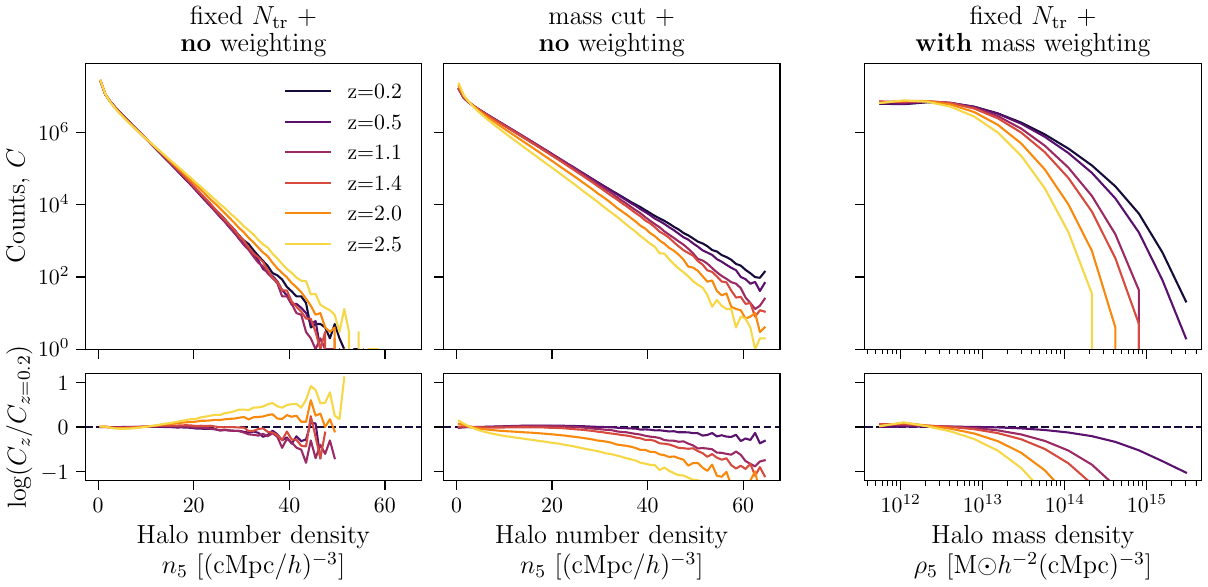}
    \caption{Redshift evolution ($z=0.2$–$2.5$) of the reconstructed halo density field for three different choices of tracer population. We consider: the $N_{\rm{tr}}$ most massive halos at each redshift, thus keeping the tracer number density constant (\textit{left}); all halos above a mass cut of $\sim10^{11}~\rm{\rm{M}_{\odot}}$/$h$ (\textit{middle}); fixed tracer number density as in the left panel, but with mass weighted densities (\textit{right}).
    Densities are computed by gridding the simulation volume into 5 (cMpc/$h$)$^3$ cells.
    \textit{Top}: histograms of halo number densities (left and middle) and mass densities (right). \textit{Bottom}: fractional differences between the histograms at each redshift and the reference redshift, $z=0.2$.}
    \label{fig:halo_densities}
\end{figure*}

We start by investigating how different tracer selections impact the density estimation. We consider three options for the tracer population: i) a fixed number density: use the $N_{\rm{tr}}$ most massive halos, ii) a mass cut: use all halos above a given mass, and iii) a fixed number density with mass weighting. For all methods, we set the minimum mass of a halo to  $\sim2\times 10^{11}\rm{\rm{M}_{\odot}}$/$h$  (50 particles), so for ii) we use all halos above this mass while for i) and iii) we select only the $N_{\rm{tr}}=134485409$ most massive halos. The fixed $N_{\rm{tr}}$ criterion is equivalent to using a constant comoving number density of $5.2\times10^{-3}$ cMpc$^{-3}$, which is consistent with the expected observable number of galaxies from state-of-the-art surveys like DESI in a lightcone \citep{DESI2024II,ABACUSSUMMIT}. 

To compare these methods, we first grid our simulation into 5 (cMpc/$h)^3$ regions and obtain halo number densities as halo counts per 5~(cMpc/$h)^3$ volume element, $n_5$. We then show histograms of the halo number densities obtained in the simulation box, in Fig.~\ref{fig:halo_densities}, for fixed $N_{\rm{tr}}$ (left, upper) and for a mass cut (middle, upper). The histogram for the mass weighted case (right, upper) is equivalently computed as halo mass per 5~(cMpc/$h)^3$ volume element, $\rho_5$ (right, upper). In the lower panels we show the relative difference between each histogram line and the $z=0.2$ line. Each color corresponds to a different redshift, and we keep this color code consistent throughout the paper.

Under-dense void environments constitute the vast majority of the universe's volume fraction \citep{Cautun2014} and Fig.~\ref{fig:halo_densities} shows that the tracers from all selection methods capture this; the lowest density regions are several orders of magnitude more numerous than the highest. 
When using i) a fixed number of tracers ($N_{\rm{tr}}$) at all redshifts (Fig.~\ref{fig:halo_densities}, left), we find more high density localities at $z=2.5$ than at $z=0.2$. This counterintuitive trend arises because maintaining a fixed number of tracers requires including progressively lower-mass halos at higher redshifts. This selection bias leads to higher tracer number densities at high $z$ in regions populated by many low-mass halos. The tracer number densities in these same regions then decrease at later times as smaller halos merge into more massive systems and low-mass halos are excluded from the tracer sample. 
This trend is opposite to the expected evolution of the density field, in which high-density regions become less prevalent at higher redshifts. This discrepancy indicates that for our setup, using a fixed number of tracers across redshifts is inadequate to reliably capture the evolution of the density field. 
The success of previous studies \citep[e.g.][]{GalarragaEspinosa2024} in recovering the expected density field evolution using this tracer selection method can likely be attributed to two factors: higher tracer number densities, which include a larger population of low-mass halos, and the use of FoF halo finders, which may be more prone to grouping particles into single objects than \texttt{compaSO}.

In the case of ii) selecting tracers via a mass cut (middle panel), the relative number of high density localities generally decreases with increasing $z$, and at all redshifts considered there are fewer voxels with $n_5 \gtrapprox 30 $ (cMpc/$h$)$^3$ than at $z=0.2$. This selection method therefore reproduces the expected redshift evolution of the density field. The downside of this choice is that we include a variable number of tracers at each redshift, making a fair comparison of properties across redshifts difficult since the identified filaments can belong to varying spatial scales. To ensure all filaments belong to the same spatial scales, we must maintain a constant number density of tracers at every redshift \citep{GalarragaEspinosa2024}.
For this reason, selecting tracers by applying a mass cut across all redshifts is also not a suitable choice.

We therefore resort to iii) fixing the comoving number density of tracers and mass weighting the density field in order to ensure that the tracer distribution is aligned with that of the matter density field. We further test this correspondence throughout the rest of this section.
A mass weighted tessellation is achieved by setting $m = m_i$ in Eq.~\eqref{DTFE_density_estimate}, where $m_i$ is the mass of the $i$-th tracer. We weight using halo masses, but in a more realistic observational setup, one could use stellar mass estimates. Now, even while maintaining a constant number density of tracers, we see from Fig.~\ref{fig:halo_densities} (right) that all redshifts have fewer regions of cluster mass compared to $z=0.2$, reflecting the nature of hierarchical structure growth. This suggests that mass weighting helps produce a more physically robust filament skeleton, in agreement with previous studies \citep[e.g.][]{Kuchner2020, Kuchner2022,Cornwell2023}. Specifically, it mitigates the influence of density field maxima that arise from high tracer number densities but do not correspond to high mass density. 

We use mass weighting for the main analysis in this paper, but we make comparisons in this section to the filament skeletons derived using the unweighted case to both verify the effectiveness of mass weighting, and to highlight trends that can be used to diagnose a topological and mass density mismatch. 
We emphasize the importance of checking this, as filament properties can fundamentally differ between the two choices, which we explicitly show in Appendix~\ref{ap:alt_results}.

\subsection{\label{subsec:persistence}Calibrating persistence}
 
We calibrate \texttt{DisPerSE} persistence, $P$, by using a method adapted from Ref.~\cite{GalarragaEspinosa2024}, based on purity and completeness arguments of the detected filament structures The original calibration procedure was devised using FoF halos, which are typically a few times larger than the \texttt{compaSO} halos that we use, and a comparatively higher number density of tracers. To account for these differences, we associate a CPmax with a halo if it is within 5 virial radii, $r_{\rm{vir}}$, of the halo. This factor of 5 helps us identify associations that would otherwise be missed in our setup.
In this work, we define a complete skeleton as one in which every CPmax is located within at least 5$r_{\rm{vir}}$, of a halo with a given mass $M$. This is quantified by the fraction: 
\begin{equation}
    f_{\rm{complete}} =
    \frac{N_{\rm{CP}}(|\boldsymbol{x}_{\rm{CP}}(P)-\boldsymbol{x}_{\rm{h}}(M>M_{\rm{th}})|\leq |5\boldsymbol{r}_{\rm{vir}}|)}{N_{\rm{CP}}(P)} .
    \label{eq:match_CP}
\end{equation}

Similarly, a pure skeleton is defined as one in which all of the most massive halos host a CPmax within 5$r_{\rm{vir}}$, which we quantify as: 
\begin{equation}
        f_{\rm{pure}} =  
         \frac{N_{\rm{h}}(|\boldsymbol{x}_{\rm{CP}}(P)-\boldsymbol{x}_{\rm{h}}(M>M_{\rm{th}}|)\leq|5\boldsymbol{r}_{\rm{vir}}|)}{N_{\rm{h}}(M>M_{\rm{th}})}.
     \label{eq:match_host}
\end{equation}
In Eq.~\eqref{eq:match_CP} and Eq.~\eqref{eq:match_host},  $N_{\rm{h}}$ is the number of halos above the mass threshold $M_{\rm{th}}$; $N_{\rm{CP}}$ is the number of CPmax at a given persistence $P$; and $x_{\rm{h}}$ and $x_{\rm{CP}}$ are respectively the halo and CPmax comoving coordinates. 

To calibrate $P$, we aim to simultaneously maximize both  $f_{\rm{complete}}$ and $f_{\rm{pure}}$. This requires us to define appropriate values of $M_{\rm{th}}$, above which we want to measure the association fractions $f_{\rm{complete}}$ and $f_{\rm{pure}}$, and then analyze how they change as a function of $P$. To assess completeness, we consider $M_{\rm{th}}$ associated with intermediate mass to cluster mass halos, so we analyze $f_{\rm{complete}}$ at $M_{\rm{th}}$ values of both $10^{12}$ and $10^{13}$ $\rm{\rm{\rm{M}_{\odot}}}$/$h$. To assess purity, we are only concerned with the most massive clusters, so for $f_{\rm{pure}}$ we set $M_{\rm{th}}=10^{15}~\rm{\rm{M}_{\odot}}$/$h$. 

We introduce an additional novel quantity called uniqueness, denoted as $f_{\rm{unique}}$ and quantify it as:
\begin{equation}
    f_{\rm{unique}} =
     \frac{N_{\rm{CP}}(|\boldsymbol{x}_{\rm{CP}}(P)-\boldsymbol{x}_{\rm{h}}(M>M_{\rm{th}})|\leq|5\boldsymbol{r}_{\rm{vir}}|)}{N_{\rm{h}}(M>M_{\rm{th}})} .
     \label{eq:match_u}
\end{equation}
Ideally, we want $f_{\rm{unique}}  = f_{\rm{pure}}$ , indicating that there are the same number of CPmax as matched halos.
However, we give less weight to this condition than the maximization of $f_{\rm{pure}}$ and $f_{\rm{complete}}$, as our setup may support halos hosting multiple CPmax. This is because the halo finder, \texttt{compaSO}, allows the center of a new halo to be defined within the outer 20\% of an already existing halo's radius. 

\begin{figure}
    \centering\includegraphics[width=0.8\linewidth]{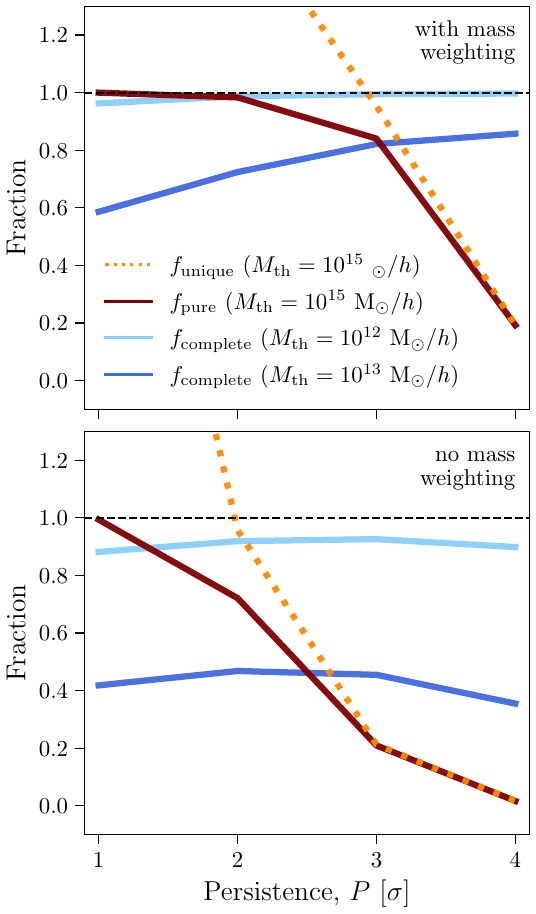}
    \caption{Persistence calibration showing CPmax - halo association fractions as a function of persistence for skeletons derived from the mass weighted (upper) and unweighted (lower) tessellations. Persistence is chosen to maximize completeness ($f_{\rm{complete}}$) and purity ($f_{\rm{pure}}$) at a given mass threshold, $M_{\rm{th}}$, while also requiring $f_{\rm{unique}}\sim f_{\rm{pure}}$. Comparing $f_{\rm{unique}}$ to $f_{\rm{pure}}$ quantifies the fraction of halos that are associated with only one CPmax.}
    \label{fig:cali}
\end{figure}

We perform the persistence calibration at $z=0.2$, and use the selected $P$ value for all other redshifts. This allows us to compare structures belonging to the same spatial scales since we have chosen to maintain a constant number density of tracers. We extract filaments from the simulation at $P$ values of 1, 2, 3 and 4, and clean them as described in Sec.~\ref{subsec:cleaning}. We then show each of our calibration fractions in Fig.~\ref{fig:cali}, as a function of persistence. The light and dark blue solid lines show $f_{\rm{complete}}$ at halo thresholds of $M_{\rm{th}}=10^{12}\,\rm{M}_{\odot}$/$h$ (intermediate mass) and $10^{13} \,\rm{M}_{\odot}$/$h$ (cluster mass), respectively; the red lines show $f_{\rm{pure}}$  at $M_{\rm{th}}=10^{15}\,\rm{M}_{\odot}$/$h$; and the orange dotted lines show $f_{\rm{unique}}$ at $M_{\rm{th}}=10^{15}\,\rm{M}_{\odot}$/$h$. 

We first consider completeness for the mass-weighted case: in Fig.~\ref{fig:cali} (upper) both the light and dark blue lines increase with persistence, indicating a removal of CPmax that are either unmatched or matched to lower mass halos. Completeness is almost 100\% for the intermediate mass threshold at $P=3$ and $4$, and $\sim$80\% of CPmax are in cluster mass halos at these persistences. The purity fraction also remains above $\gtrsim$ 80\% up to $P=3$, but drops rapidly to $<$20\% at $P=4$. For $P<3$, the uniqueness fraction is significantly $>f_{\rm{pure}}$, so we choose $P=3$ as the optimal persistence threshold. 

We compare this to the equivalent calibration procedure for the unweighted case (Fig.~\ref{fig:cali}, lower panel), and find substantially lower completeness and purity fractions. 
This reflects a key assumption of our calibration procedure: that the topological field traces the underlying mass density field. This assumption is not satisfied when using the unweighted tracer field.
Consequently, the unweighted skeleton favors a lower persistence threshold of $P=2$, while achieving purity and completeness fractions approximately half those of the weighted case. We also find a significant difference in completeness between cluster and intermediate-mass halos. This can be understood in terms of regions populated by several low- to intermediate-mass halos. Although these regions do not necessarily contain a large amount of mass, they are identified by \texttt{DisPerSE} as CPmax since they contain a high number density of halos. This further demonstrates that, for our halo catalogue, when using a fixed number density of unweighted tracers, the topological maxima do not reliably coincide with the nodes of the cosmic web. 

\subsection{\label{subsec:cleaning}Cleaning \texttt{DisPerSE} outputs} 
\texttt{DisPerSE} can often lead to an excess of CPs at the edges of the simulation volume as found in previous work \citep[e.g.][]{GalarragaEspinosa2020,Malavasi2020}. This issue has previously been dealt with by i) removing filaments and CPs from the outer edges of the box or ii) cleaning: removing CPmax which have only one filament connected to them, under the pretense that nodes should have more than one filament connection \citep{Codis2018}, as well as the one connected filament. Filaments that have zero lengths (maxima and saddle at the same location) and their associated CPs are also removed during cleaning. We find that by using periodic\footnote{Periodicity is achieved by using the \texttt{-periodic} flag, not just \texttt{-btype periodic}.} boundary conditions, the excess CP problem is avoided altogether. However, we still apply the cleaning procedure as it is physically motivated and ensures the removal of artifacts that may not be trustworthy. Overall, the cleaning procedure removes $\leq$ 1\% of filaments.

In addition to cleaning, we also make two conservative resolution cuts. The first is based on the expected mean spacing between our halo tracers, calculated as ($V /N_{\rm{tr}}$)$^{1/3}$ $\approx$ 4~cMpc/$h$; we disregard filaments below this length.  
The second cut requires our filaments to be highly contrasted with respect to the background density, and ensures a well sampled and well traced structure. We explain the latter in more detail in Sec.~\ref{subsec:linearmass}, when we introduce linear mass density.

\subsection{\label{subsec:checks}Visual skeleton checks}
\begin{figure}
    \centering
    \includegraphics[width=0.99\linewidth]{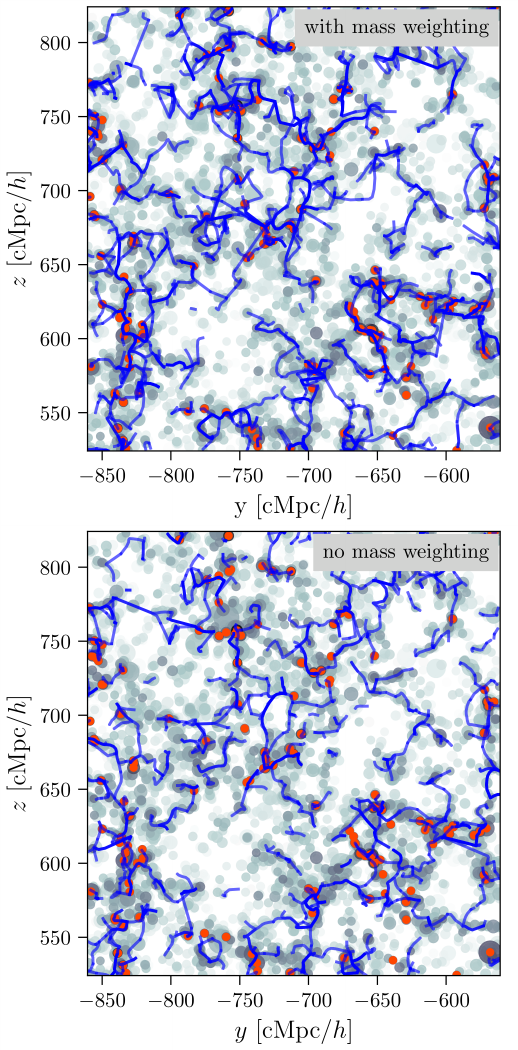}
    \caption{Filaments (blue) derived after mass weighting (upper panel) and with no mass weighting (lower panel). Both panels present an identical region of the simulation that is 20 cMpc/$h$ thick. The halo field is shown in the background by the grey markers, where a lighter (darker) shade corresponds to a halo with less (more) mass. Red markers denote halos with masses $> 10^{13.5}\rm{\rm{M}_{\odot}}$/$h$.}
    \label{fig:fil_visuals}
\end{figure}
To further compare the un-weighted and mass weighted cases, we visualize filaments from each calibrated skeleton in Fig.~\ref{fig:fil_visuals}. We show the filament skeleton (in blue) from the weighted tessellation at $P=3$ in the upper panel, and from the unweighted one at $P=2$ in the lower panel. The halo field slice is a 20 cMpc/$h$ thick projection in the x direction, and identical regions are shown between the two panels for ease of comparison. We mark halos with masses $> 10^{13.5}\rm{\rm{M}_{\odot}}$/$h$ in red so that we can visualize how well the calibrated skeletons align with the massive clusters of the web. While some filaments appear, by eye, to trace similar structures between the two panels, overall the mass weighted projection appears to 
more reliably coincide with the clusters than the unweighted case. This reflects the differences in purity and completeness fractions shown in the calibration investigation of Fig.~\ref{fig:cali}. This visual check further supports mass weighting as a way to bring the CPmax into better alignment with the nodes of the web.

\subsection{\label{subsec:nodemass}Validation against node halo mass}

Another test that we do to validate our skeleton is to compare the distribution of halo masses at the CPmax endpoint of the filament, with the distribution of masses in our tracer sample. From here on, we refer to the \textit{node halo} as the most massive halo that is associated with the CPmax of a filament, and thus the node halo mass is the mass of this halo. 

\begin{figure}
    \centering
    \includegraphics[width=\linewidth]{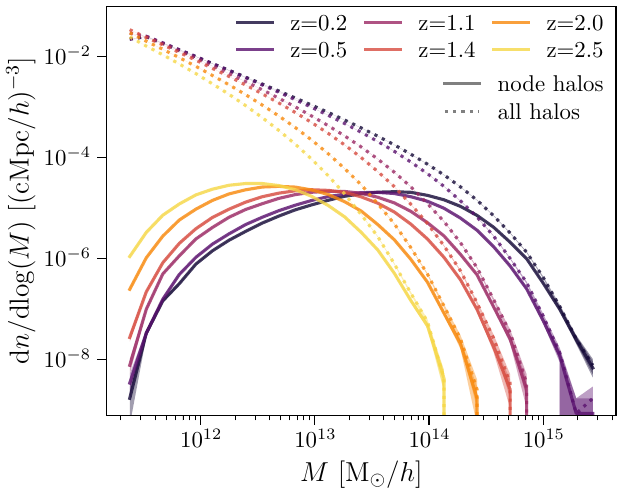}
    \caption{Halo mass function from $z=0.2$ to $2.5$, indicated by different colors, computed using all tracer halos (dotted lines) and the node halos (solid lines). The node halos are counted only once, regardless of how many filaments are connected to the same node. Shaded bands correspond to Poisson uncertainties.}
    \label{fig:node_mass_evol}
\end{figure}

In Fig.~\ref{fig:node_mass_evol}, we compare the halo mass function of the node halos to the halo mass function of all halos that we used as tracers. The former are shown as solid lines and the latter as dotted lines, with different colors corresponding to different redshifts. To compute the node halo mass function, we count each node halo only once, regardless of how many filaments are connected to it. We see that the two mass functions closely overlap at the high mass end for every redshift, meaning that the identified CPmax correspond to the most massive structures at any given redshift. Additionally, we checked that the skeleton derived without mass weighting has a node halo mass function with poorer overlap at the high mass end, but this is omitted from Fig.~\ref{fig:node_mass_evol} for clarity. 

For both halo mass functions in Fig.~\ref{fig:node_mass_evol}, we find that the maximal halo masses increase towards later times. This is consistent with the growth and formation of more massive halos which become the new nodes of the web. Filaments are also thought to contribute to this halo growth by funnelling matter along the direction of their spines and into the nodes. We further examine the relationship between node halo mass and filament linear mass density in Sec.~\ref{sec:relations}.  

\subsection{Summary}
To summarize, we use \texttt{DisPerSE} to estimate the density field using a mass-weighted halo distribution composed of the $N_{\rm{tr}}$ most massive halos at each redshift. We have verified that mass weighting helps to bring the topological maxima into better alignment with the mass density maxima. Filaments are then identified and filtered through based on a specified persistence threshold which we have calibrated to $P=3$. We use this persistence threshold to extract filaments at every redshift, and subject the resulting filament skeletons to cleaning procedures. We additionally verify that at every redshift, the most massive halos are identified as the nodes of the cosmic web. We identify the following number of filaments at every redshift: $z=0.2$ : 2506909, $z=0.5$ : 2509328, $z=1.1$ : 2350511, $z=1.4$ : 2260147, $z=2.0$ : 2133937, $z=2.5$ : 1933026. 

\section{\label{sec:length}Filament Length}
Here, we present our results on filament lengths in the \textsc{AbacusSummit} simulation. Filament length is defined as the sum of the straight line distances between the sampling points along each filament. We remind the reader that these points correspond to the halos residing along the filament, between a CPmax and a saddle point.

\subsection{\label{subsec:box_size}Impact of the simulation volume}

\begin{figure}
    \centering
    \includegraphics[width=\linewidth]{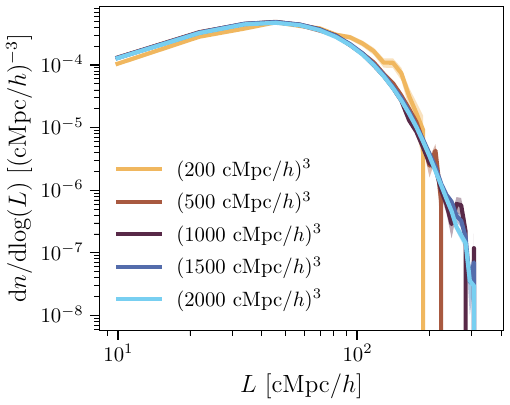}
    \caption{Filament length function computed for filaments extracted from different box volumes, indicated by different colors, using identical \texttt{DisPerSE} settings. Shaded bands correspond to Poisson uncertainties. Each volume cut is taken from the same box, progressively increasing in size about the center.}
    \label{fig:box_size}
\end{figure}

The \textsc{AbacusSummit} simulation has a volume that is 8 times greater than the current largest simulation used for filament studies \citep{Singh2026}, allowing us to effectively evaluate box size as a systematic. We take cuts from our volume at $z=0.2$, progressively expanding about a pre-defined center, to obtain boxes of side length 200, 500, 1000, 1500 and 2000~cMpc/$h$. We apply the same filament finding pipeline as detailed in Sec.~\ref{sec:data_methods}, employing \texttt{DisPerSE} with a persistence of $P=3$ and subjecting each skeleton to cleaning. We show the resulting filament length functions in Fig.~\ref{fig:box_size}.

Our results reveal a clear dependence of the filament length distribution on simulation volume at the high-length end of the distribution. The distributions become consistent for box volumes \(V \geq 1~(\mathrm{cGpc}/h)^3\), extending to a maximum filament length of approximately 300~cMpc/$h$. However, smaller volumes fail to capture the longest filaments, resulting in a systematic truncation of the length distribution. At lengths below approximately 150~cMpc/$h$, the distributions are largely consistent across all volumes, with the largest deviations seen in the smallest box, which contains the fewest filaments.

We adopt the full \((2\,\mathrm{cGpc}/h)^3\) volume for our analysis to maximize statistical power.
The convergence of the distributions suggests that a volume 8 times smaller, corresponding to \((1\,\mathrm{cGpc}/h)^3\) would be sufficient to recover the full filament length distribution, potentially reducing the computational cost substantially.

\subsection{\label{subsec:lengthfunc} Filament length functions}
\begin{figure}
    \centering
    \includegraphics[width=\linewidth]{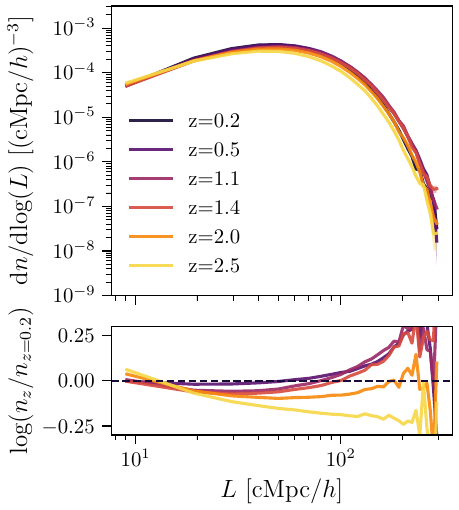}
    \caption{The redshift evolution of the filament length function from $z=0.2$ to $2.5$. We show Poisson uncertainties as shaded bands, but find they are minimal. The lower panel shows the relative fractional difference between the length functions at each redshift compared to that at $z=0.2$.  }
    \label{fig:lengthfunc_weighted}
\end{figure}

We now investigate the redshift evolution of the filament length function.
We compute the length function by counting the number of filaments in 30 log-spaced bins between 4 and 300~cMpc/$h$. The resulting distributions are shown in the upper panel of Fig.~\ref{fig:lengthfunc_weighted}, with different colors indicating different redshifts. The Poisson errors computed using filament counts per length bin are shown as shaded bands, but the uncertainties appear small as we still recover between 10 and 20 thousand filaments longer than 150~cMpc/$h$.

At all redshifts, we find there are more short than long filaments and overall, we recover a progressively greater number of filaments with time which is consistent with previous findings on filament redshift evolution \citep[e.g.][]{Wu2025,GalarragaEspinosa2024}. This can be explained by an increase in clustering towards later times and the formation of more massive halos. These higher density peaks lead to the emergence of more CPmax so new filaments of all lengths are initially formed. 

The lower panel of Fig.~\ref{fig:lengthfunc_weighted} shows the logarithmic ratio of the filament length functions at each redshift relative to the reference distribution at $z=0.2$ Across the full range of filament lengths, large changes occur between $z=2.5$ and $z=2.0$, reflecting a period of rapid filament formation. During this interval, the abundance of filaments shorter than 20~cMpc/$h$ decreases by approximately 10\%, while that of longer filaments increases by approximately 53\%. This trend may in part reflect halo mergers, as they can cause the joining of shorter filaments into longer ones \citep{Cadiou2020}. On the other hand, the smallest changes in the length function occur between $z=1.4$ and $0.5$. The relative stability during this time suggests that there exists a balance between the processes acting to change filament length, including breaking/merging and expansion/contraction. This is in part supported by \citet{GalarragaEspinosa2024} who find that at any time, filament expansion is equally as probable as contraction. As our results reflect global length statistics, it is not possible to determine the relative contribution of each of these processes. A study that tracks the individual evolution of filaments would allow us to disentangle these processes and will be the subject of an upcoming work.

Fig.~\ref{fig:lengthfunc_weighted} also shows that filaments shorter than $\sim$ 100~cMpc/$h$ exhibit relatively small changes in time, typically less than 0.2 dex. In contrast, the abundance of filaments longer than $\sim$ 100~cMpc/$h$ exhibits changes up to 4 times larger and in three distinct stages. First, we find the number of long filaments doubles between $z=2.5$ and $1.4$, then the length function remains relatively stable between $z=1.4$ and $0.5$, and finally there is an approximate 30\% decrease in the number of filaments towards lower $z$ . The latter stage coincides with the onset of accelerated expansion, at $z\sim0.6$, and DE-matter equivalence at $z\sim0.3$. We discuss the possible implications of this in the context of our observed length function evolution in Sec.~\ref{sec:discuss}.

\section{\label{sec:mass} The boundary and linear mass density of filaments}
Recent work has shown that gaseous linear mass density can be used to organize the diversity of gas properties within cosmic filaments \citep{GalarragaEspinosa2026}, which prompts us to investigate its total matter counterpart. In this section, we detail the computation of linear mass density, derived from both the matter field and halos, and its redshift evolution. This requires us to start with the definition of a filament boundary within which to measure mass.

\subsection{\label{subsec:radius}A characteristic filament radius}
In analogy to the halo splashback radius \citep{Diemer2014,Adhikari2014,More2015}, we use the minimum of the density derivative profile as the characteristic radius of the filament as previously done in Refs.~\cite{Wang2024,Jhee2026}. To compute the log derivative density profiles at each redshift, we use 15 logarithmically spaced radial bins and assume each filament is composed of cylindrical segments. To avoid contamination from the nodes, we remove segments inside 3$r_{\rm{vir}}$ and compute median segment densities for each filament.  

Measuring the width of a single filament is challenging, as we only have access to a 3\% subsample of particles, resulting in individual radial profiles that are noisy. Computing per filament profiles is also computationally expensive, so we instead choose to stack profiles for a sample of 10000 randomly selected filaments to obtain an average characteristic radius per redshift. This is a small fraction of our entire population, but we have verified that results begin to converge on the same radial values after only $O(10^2)$ filaments, with an increased number of samples leading to smoother profiles. 

\begin{figure}
    \centering
    \includegraphics[width=\linewidth]{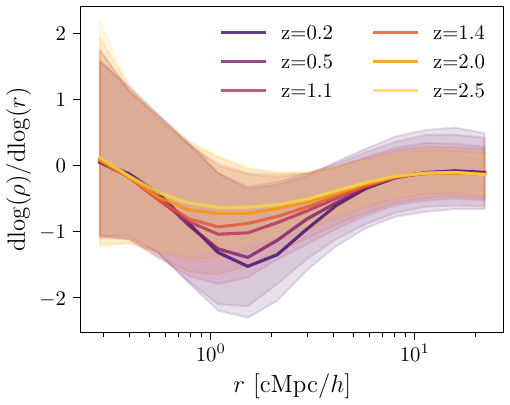}
    \caption{Log-derivative radial density profiles from $z=0.2$ to $2.5$, indicated by different colors, computed using 15 logarithmically spaced bins. Solid lines indicate the median profiles of 10000 filaments and the shaded regions correspond to $\pm1\sigma$. The minima of the median profiles are used to determine the characteristic filament boundary per redshift, in analogy to the halo splashback radius.}
    \label{fig:radial_profiles}
\end{figure}

In Fig.~\ref{fig:radial_profiles} we show the median log derivative density profiles as solid lines, with shaded bands corresponding to $\pm1\sigma$ variations across our filament sample. These errors are larger where we have thin shells near the filament core. Colors indicate the radial profiles for different redshifts. We find that the minima are deeper for lower redshifts and occur at higher radial values. This suggests that the filament is increasing in density relative to the background over time, with the boundary becoming wider and more well defined. The final adopted filament radii are the approximate minima of these profiles which, from low to high $z$, are $R_{\rm{fil},\it{z}}\approx${ 1.5, 1.4, 1.4, 1.3, 1.1, 1.1}, respectively. We comment on these derived values with respect to the literature in Sec.~\ref{sec:discuss}.

\subsection{\label{subsec:linearmass}Linear mass density }
We define linear mass density as
\begin{equation}
    \Lambda = \frac{\sum_i m_i(|r_i|<|R_{\rm{fil}, \it{z}}|)}{L'}
    \label{Eq:lambda}
\end{equation}
where $R_{\rm{fil},\it{z}}$ is the filament radius at a given $z$ as calculated in the previous subsection (Sec.~\ref{subsec:radius}) and $m_i$ is the mass of tracer $i$ at a radial distance $r_i$ from the filament spine. To compute $\Lambda$, we again exclude all segments within a radius of 3$r_{\rm{vir}}$ of the node halo, and subtract the length of these segments from the total filament length $L$, to get $L'$. 

\begin{figure}
    \centering
    \includegraphics[width=\linewidth]{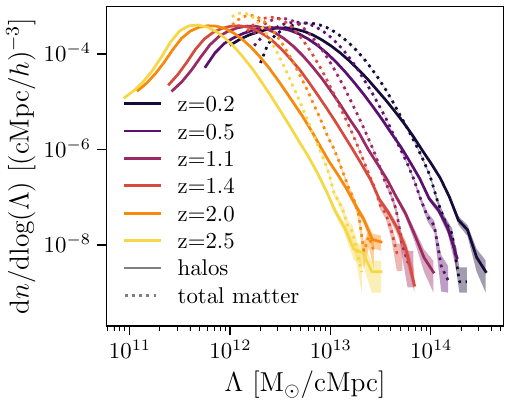}
    \caption{Linear mass density function from $z=0.2$ to $2.5$, indicated by different colors, computed using the total matter particles (dashed lines) and halos (solid lines). Poisson uncertainties are shown by the shaded bands.} 
    \label{fig:linemass_zevol}
\end{figure}

Fig.~\ref{fig:linemass_zevol} shows the linear mass density function of filaments at each redshift, with shaded bands corresponding to Poisson uncertainties. We have computed $\Lambda$ using the mass of the total matter particles (dotted lines) and halos (solid lines) within $R_{\rm{fil},\it{z}}$, in accordance with Eq.~\ref{Eq:lambda}. From here on, we refer to linear mass density as inferred from the total matter as $\Lambda_{\rm{M}}$ and as inferred from halos as $\Lambda_{\rm{h}}$. In a similar way to \citet{GalarragaEspinosa2026}, we implement a contrast criterion which involves comparing the linear mass density of each filament to the background linear mass density, $\Lambda_{\rm{bkg}}$ (i.e. the expected linear mass density if all tracers were uniformly distributed throughout the box volume). This is calculated as:
\begin{equation}
    \Lambda_{\rm{bkg}}=\pi R_{\rm{fil},\it{z}}^2 \sum_im_i/V ,
    \label{eq:lambda_bkg}
\end{equation}
where the sum is over all tracer masses (either halos or total matter particles) used at each redshift. We remove filaments with $\Lambda <$  $3\Lambda_{\rm{M,bkg}}$ or $3\Lambda_{\rm{h,bkg}}$ and detail our motivation for choosing the factor of 3 in Appendix~\ref{ap:contrast}. We implement this cut in addition to specifying a persistence threshold: the latter ensures topological robustness between the filament ends, while the contrast criterion ensures a well sampled structure along the full filament length.

The linear mass functions in Fig.~\ref{fig:linemass_zevol} all show peaked distributions followed by a steep decline towards higher $\Lambda$ values. This indicates that the highest density filaments are the rarest at each redshift, while the bulk of filaments have mean linear mass densities that shift from approximately $10^{12}~\rm{M}_\odot/$cMpc at $z=2.5$ to $10^{13}~\rm{M}_\odot/$cMpc at $z=0.2$. The population of low-$\Lambda$ filaments, residing to the left of the peak, may include younger structures or filaments that have recently undergone a lengthwise expansion. On the opposite side, the high-$\Lambda$ regime may include older filaments that have had more time to accrete matter from their surroundings. The emergence of the filament linear mass density function goes beyond the scope of this work, but presents an interesting topic for future study.

Fig.~\ref{fig:linemass_zevol} also shows that both $\Lambda_{\rm{h}}$ and $\Lambda_{\rm{M}}$ evolve in a similar way with redshift, shifting to higher $\Lambda$ values with decreasing $z$.
This indicates that on average, filament mass increases over time. As shown in Fig.~\ref{fig:radial_profiles}, filaments also become wider over time, which naturally means that we include a greater amount of mass within their boundaries when computing $\Lambda$. To determine how much mass is due to an increasing filament width, we compute the expected mass increase for a filament which increases in radius from 1.1~cMpc/$h$ at $z=2.5$ to 1.5~cMpc/$h$ at $z=0.2$, while maintaining a constant density. We then compare this to the average mass increase as measured from the change in $\Lambda$. We find that radial expansion only accounts for 11\% of the mass increase as derived from the mean $\Lambda_{\rm{h}}$ shift, and 23\% as derived from $\Lambda_{\rm{M}}$. This implies that filaments are not just expanding -- they are also accreting matter from their surrounding environment. 

\begin{figure*}
    \centering
    \includegraphics[width=\linewidth]{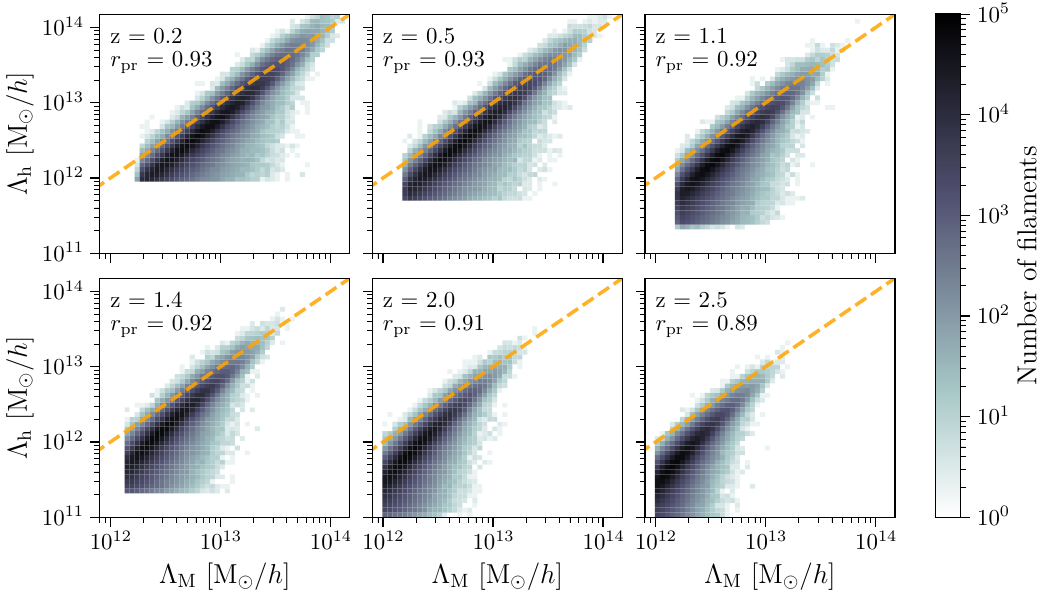}
    \caption{2D histograms of filament linear mass density as inferred from halos, $\Lambda_{\rm{h}}$, vs. that inferred from the total matter, $\Lambda_{\rm{M}}$, where the color bar indicates the number of filaments in each bin. The one-to-one relations are shown in orange dashed lines and the text in each panel indicates the redshift and Pearson rank coefficient $r_{\rm{pr}}$.}
    \label{fig:DM_vs_halos}
\end{figure*}

We find that the $\Lambda_{\rm{h}}$ functions extend to slightly higher values than their $\Lambda_{\rm{M}}$ counterparts. 
We have checked that this is a consequence of how $\Lambda_{\rm{h}}$ is calculated: we attribute the entire mass of a halo to the mass of a filament if its center lies within the filament boundary. 
This means that when a halo's radius extends beyond the filament boundary, we include matter that does not truly lie inside the filament. Large halos, which on average are also more massive, are more likely to extend beyond the filament boundary as they have radii of comparable size to our filament radii. We identify this as a systematic overestimation of linear mass density that impacts the high $\Lambda$ regime to a greater extent. In Appendix~\ref{ap:linear_mass_density}, we compare to an alternative method in which we only include a halo's mass if its entire radius is within the filament boundary. 

Finally, we find that the $\Lambda_{\rm{h}}$ functions peak at lower $\Lambda$ values, and exhibit lower $\Lambda$ tails which are not present in the $\Lambda_{\rm{M}}$ case. This may suggest that many filaments contain substantial amounts of matter outside the halo boundaries, in the form of diffuse matter. We investigate this in more detail in the following subsection.

\subsection{Evaluating halos as a proxy for total matter}

In Fig.~\ref{fig:DM_vs_halos} we show 2D histograms to compare the linear mass densities of individual filaments, using the total matter on the x-axis and halos on the y-axis. The color bar indicates the number of filaments per bin, each panel corresponds to a different redshift, and the orange dashed lines indicate the one-to-one relation.
At all redshifts, an asymmetry around the orange dashed line is evident, with more filaments lying below than above it. This is consistent with Fig.~\ref{fig:linemass_zevol}, where we find that the $\Lambda_{\rm{h}}$ distribution typically peaks at lower $\Lambda$ values than the $\Lambda_{\rm{M}}$ distribution. We find that 60-70\% of the matter within an average filament is diffuse, consistent with the general expectation that not all matter is bound to halos. We recall that our minimum halo mass is $\sim2\times 10^{11}\rm{\rm{M}_{\odot}}$/$h$  (50 particles), and therefore with better resolution, one may find more mass bound to halos.

To quantify how well halos can be used as a proxy for the total matter field, we also compute the Pearson rank coefficient, $r_{\rm{pr}}$, between $\Lambda_{\rm{h}}$ and $\Lambda_{\rm{M}}$ and display the results in the upper left corners of each panel. We find that the average of the $r_{\rm{pr}}$ values is $\approx$0.92, indicating a strong linear correlation. This means that the bias introduced by halos can be well predicted and supports the use of $\Lambda_{\rm{h}}$ as a proxy for $\Lambda_{\rm{M}}$.

\begin{figure*}
    \centering
    \includegraphics[width=\linewidth]{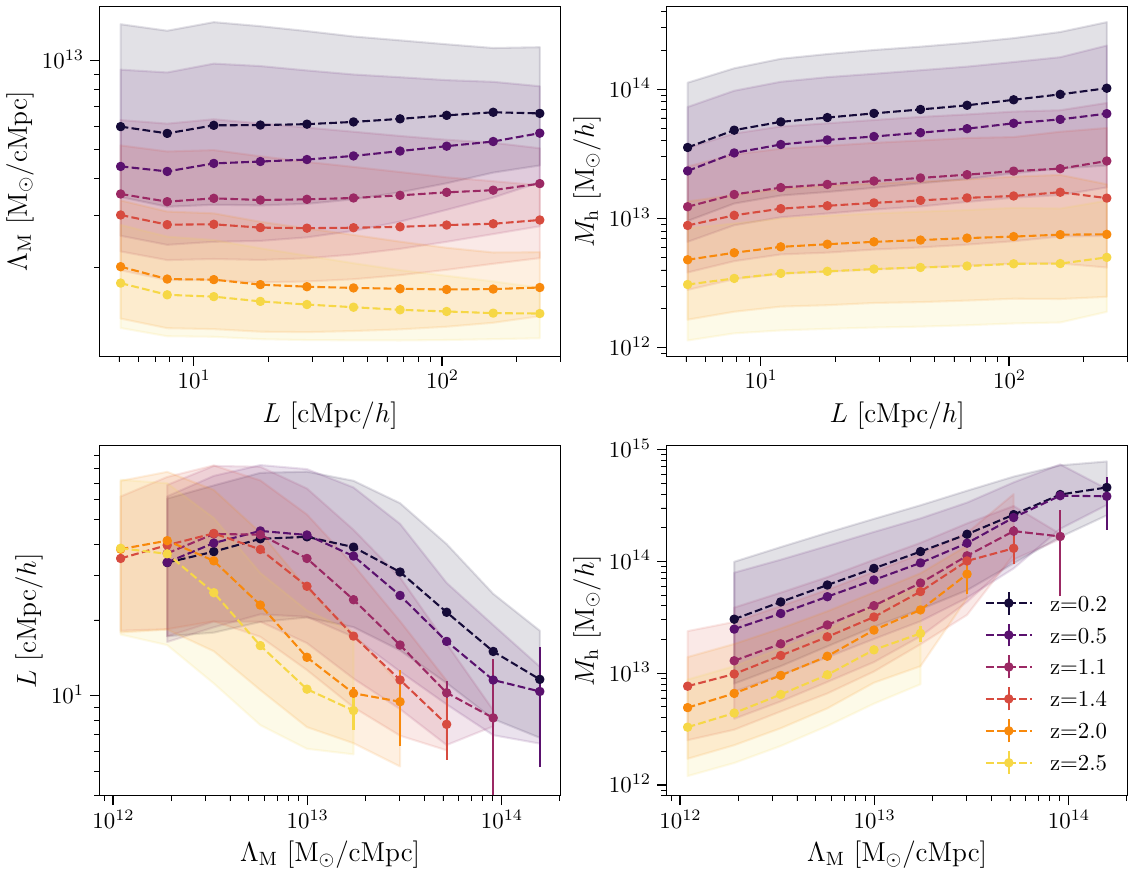}
    \caption{\textit{Upper panels}: Median linear mass density of the filaments (left panel), and the median mass of their associated node halos (right panel) in bins of filament length. \textit{Lower panels}: Median node halo mass (left panel), and the median filament length (right panel) for filaments binned by their linear mass density. All panels show the relations at each redshift from $z=0.2$ to $2.5$ in different colors. Markers denote the bin centers, errorbars represent Poisson uncertainties and shaded bands mark the 16th and 84th percentiles.}
    \label{fig:binned_stats}
\end{figure*}

\section{\label{sec:relations}characterizing filaments}
To establish the intrinsic characteristics of filaments and the theoretical correlations between their properties, we use $\Lambda_{\rm{M}}$ throughout this section. 

\subsection{\label{subsec:correlations}Exploring correlations between properties} 
We start by exploring correlations between filament properties. We focus here on the relations between filament length $L$, linear mass density $\Lambda_{\rm{M}}$ and node halo mass $M_{\rm{h}}$. The four panels in Fig.~\ref{fig:binned_stats} present the relations between these properties. Here, the x-coordinate of each marker corresponds to the center of a bin, and we show Poisson uncertainties as vertical errorbars – however, these are not visible in the upper two panels as even the least populated bin has $>$1000 filaments. 
Every redshift is shown, as usual, in different colors, and we indicate the 16th and 84th percentiles with shaded bands. 

Starting with length, we split filaments into 10 log-spaced bins between 4 and 300\,cMpc/$h$. We then calculate the median $\Lambda_{\rm{M}}$ of the filaments (Fig.~\ref{fig:binned_stats}, upper left), and the median $M_{\rm{h}}$ of their associated node halos (Fig.~\ref{fig:binned_stats}, upper right) in each $L$ bin. We find the median $\Lambda_{\rm{M}}$ and $M_{\rm{h}}$ change very little along the range of filament lengths and the 16th to 84th percentile bands are wide, indicating a large degree of individual object scatter. This suggests that filament length does not drive variations in either the linear mass density, or the masses of the halos at their nodes. There is a stronger dependence on redshift, with both linear mass density and node halo mass scaling upwards with decreasing $z$ in all length bins, as expected from Fig.~\ref{fig:linemass_zevol} and Fig.~\ref{fig:node_mass_evol}, respectively. 

We repeat a similar procedure for the lower two panels of Fig.~\ref{fig:binned_stats}, this time binning filaments by linear mass density as shown on the x-axis. We show the median $L$ of the filaments (left) and median $M_{\rm{h}}$ of their associated node halos (right) in each $\Lambda_{\rm{M}}$ bin. We find that, binning by linear mass density reveals stronger correlations between these secondary properties than binning by filament length. This is consistent with recent work that finds linear mass density can be used to organize the diversity of filament properties \citep{GalarragaEspinosa2026}, which may suggest it is a stronger characteristic of filaments than length.

Our results from the lower panels of Fig.~\ref{fig:binned_stats} show that filaments with the highest linear mass densities are typically shorter and connected to the most massive halos compared to low density filaments, which are typically longer and connected to less massive halos. This may suggest that short filaments reside mostly in denser regions of the web, allowing them to on average accumulate more mass per unit length. Conversely, longer filaments may be more likely to pass through underdense regions and therefore have lower masses per unit length. This is consistent with findings from Refs.~\cite{GalarragaEspinosa2021,GalarragaEspinosa2020,Zhang2024}.

Now focusing on the lower left panel of Fig.~\ref{fig:binned_stats}, the $L-\Lambda_{\rm{M}}$ curves shift horizontally, to higher values of linear mass density with decreasing redshift, again consistent with our previous finding that filaments are accreting matter and become more massive over time (Fig.~\ref{fig:linemass_zevol}). 

Finally, in the lower right panel, we find the median $\rm{M}_h - \Lambda_{\rm{M}}$ curves exhibit the strongest correlation amongst all properties, suggesting a close connection between the average linear mass density of a filament and the mass of its node halo. This may reflect a mutual relationship: denser filaments provide a larger reservoir of material for accretion onto their node halos, while the mass of the node halos may, in turn, influence the amount of mass that can be supported along the connecting filaments. The relationship also scales upwards with redshift, which we explore further in the next subsection.

\subsection{Linear mass density - node halo mass relation}

 \begin{figure}
     \centering
     \includegraphics[width=\linewidth]{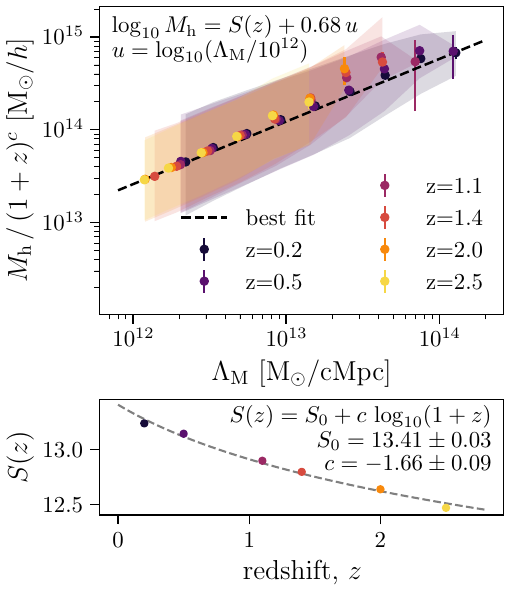}
     \caption{Upper: rescaled median node halo mass values for filaments binned by linear mass density. Colors represent redshifts, shaded bands indicate the 16th and 84th percentile ranges and error bars indicate Poisson uncertainties. The black dashed line gives the best fit according to the function given in the upper left corner, with the redshift dependent scaling factor, $S(z)$ as determined in the lower panel. Lower: Best fit scaling function for $S(z)$ shown by the grey dashed line, with the exact functional form and best fit parameter values given in the upper right corner. Individually fit $S(z)$ values for each redshift are shown by the colored markers, with the same color coding as in the upper panel.}
     \label{fig:linemass_nodemass_scaling}
 \end{figure}
 
To quantify the relationship between filament linear mass density and node halo mass, we fit a power law of the form
\begin{equation}
\log_{10}(M_{\rm{h}})= S(z) + pu,
\label{eq:fit_function}
\end{equation}
where 
\begin{equation}
    u = \log_{10}(\frac{\Lambda_{\rm{M}}}{10^{12}}),
\end{equation}
$p$ is a free parameter, and $S(z)$ is a redshift dependent scaling. We first perform a least-squares fit to Eq.~\eqref{eq:fit_function} for all filaments at every $z$, to obtain a best fit power law index of $p=0.68$. For every $z$, we additionally obtain an $S(z)$ value which we show in the lower panel of Fig.~\ref{fig:linemass_nodemass_scaling}, with the color of each marker corresponding to the redshift. To determine the redshift dependence of the normalization, we fit the resulting $S(z)$ values with
\begin{equation}
    S(z)=S_0 + c\log_{10}(1+z),
    \label{eq:A_scaling}
\end{equation}
where the grey dashed line shows the best fit, yielding $S_0=13.41=S(z=0)$, and $c=-1.66$. 

In the upper panel of Fig.~\ref{fig:linemass_nodemass_scaling}, we test the resulting scaling relation against our data. We use the fitted redshift dependence of $S(z)$ to rescale $M_{\rm{h}}$, using the same data as in the $\Lambda_{\rm{M}}$ vs. $M_{\rm{h}}$ relation measured in Fig.~\ref{fig:binned_stats}. 
The best fit is shown by the black dashed line and suggests that the relationship between node halo mass and linear mass density can be well described by a universal function taking the form of Eq.~\eqref{eq:fit_function} with a redshift-dependent normalization given by Eq.~\eqref{eq:A_scaling}. This suggests that filaments and their node-halos co-evolve, highlighting the importance of accounting for both contributions when developing more accurate halo and/or filament formation models.

 \section{\label{sec:discuss}Discussion}
In Sec.~\ref{subsec:lengthfunc} we focused on the redshift evolution of the filament length function.
We find that our length function differs significantly from Ref.~\cite{Cautun2014} due to their use of a different filament finder and hence filament definition. 
However, even when the filament finder is the same, differences between results can still arise due to tracer type \citep{Zakharova2023}. Our length function is therefore most comparable to, and most consistent with, the results presented in Ref.~\cite{GalarragaEspinosa2024} as we share a more similar methodology.
Furthermore, we show in Appendix~\ref{ap:alt_results} that (not) mass weighting can also impact the perceived evolution of the length function, highlighting the importance of accounting for methodological differences so that they can be disentangled from true physical discrepancies.

In our analysis of the length function, we find that filaments $\gtrapprox100$~cMpc/$h$ exhibit the strongest redshift evolution (Fig.~\ref{fig:lengthfunc_weighted}). This evolution is non-linear and proceeds through three main stages, as described in Sec.~\ref{subsec:lengthfunc}. These evolutionary stages are qualitatively similar to those reported by \citet{Wu2025}, although a quantitative comparison is challenging given the differences in the redshifts and filament scales probed.
In particular, we find a 30\% decrease in the relative abundance of long filaments between $z=0.5$ and $z=0.2$. This evolution coincides with the onset of accelerated expansion ($z\sim0.6$) and matter-DE equality ($z\sim0.3$), suggesting a possible connection between the two.

During accelerated expansion, large scale radial accretion slows, but matter may still flow parallel to the filament spine, i.e. along the filament. When there is sufficient matter transport along the filament and towards the node, and insufficient matter replenishment from the surroundings, a filament may break. Filaments with lower linear mass densities are expected to be most susceptible to these changes, and from Fig.~\ref{fig:binned_stats}, we find that filaments with lower linear mass densities are also typically longer. This may mean that DE domination impacts long filaments to a greater extent than short filaments. An increase in the rate of fragmentation of long filaments would explain both the decrease in their abundance between $z=0.5$ and $z=0.2$, and the increase in the abundance of shorter filaments (Fig.~\ref{fig:lengthfunc_weighted}). However, establishing a causal link requires a more detailed investigation.

In addition to the length function, we present the linear mass density function of filaments, measured using both the total matter content and only the matter contained within halos. To determine linear mass density, we first define a filament boundary, which we compute in analogy to the splashback radius. The radial values we find are similar in magnitude to other studies who adopt the same boundary definition \citep[e.g.][]{Jhee2026, Wang2024}.
We find that the characteristic filament width exhibits growth from $\sim1.1$\,cMpc/$h$ at $z=2.5$ to $\sim1.5$\,cMpc/$h$ at $z=0.2$,  which is consistent with the redshift evolution results presented in Refs.~\cite{Jhee2026,Ramsoy2021} but not Ref.~\cite{Wang2024}. 
However, \citet{Wang2024} do not use a fixed number of tracers at every redshift, so the scales of their filaments may differ between redshifts, making a fair assessment of property evolution difficult. 

Our results show that, as redshift decreases, filaments increase in $\Lambda$, and that the median linear mass density is positively correlated with the median node halo mass, following a universal relation across redshifts.
\citet{Mandelker2018} also present a relationship between $\Lambda_{\rm{M}}$ and $M_{\rm{h}}$. 
However, their work considers stream-fed halos (i.e. halos that are fed by narrow streams of cold, dense gas) on kpc-scales, in the region where the streams enter the halo, and at redshifts above $z\sim2$. On the other hand, we focus on Mpc-scale cosmic filaments, exclude the region within 3$r_{\rm{vir}}$ of a halo, and work at predominantly lower redshifts from $z=2.5$ to $z=0.2$. 
\citet{Mandelker2018} derive a power law index of $\approx$ 1.30, in their relationship between $\Lambda_{\rm{M}}$ and $M_{\rm{h}}$, which is steeper than the index of 0.68 we find. However, we have tested that, if we instead consider only filament segments which are within $3r_{\rm{vir}}$ of the node halo of any mass, we find that the best fit power law index becomes 1.14, bringing the models into better agreement with each other. It is interesting to note the similarities in our $\Lambda$-$M_{\rm{h}}$ relations, despite probing different scales and $z$ ranges. 

Finally, our results from Fig.~\ref{fig:linemass_nodemass_scaling} suggest that the larger gravitational potential of a more massive node halo may play a role in determining the maximal amount of mass a filament can sustain. At the same time, a greater gravitational potential of the halo could enhance the amount of matter accreted onto the halo from the filaments. This difference highlights the complex interplay between mass accretion onto filaments and mass transport along them. Further work is needed to understand how this mutual relationship influences the co-evolution of filaments and their node halos. 

We have characterized filaments and the evolution of their properties in a $\Lambda$CDM universe, assuming a \textit{Planck} cosmology \cite{Planck2018}, but it is expected that the evolution of these properties may depend on the underlying cosmology.
Some works have already indicated that filaments contain substantial cosmological information \citep[e.g.][]{Garcia-Bellido2026,Wu2025,Bonnaire2022,Sunseri2025} and others have already predicted the spatial extent of filaments reasonably well assuming primordial Gaussianity \citep{Feldbrugge2025}. A natural extension of this work would therefore be to repeat a similar chain of analysis for simulation boxes of different cosmologies to test the sensitivity of filament properties as a cosmological probe.

\section{\label{sec:conc}Conclusions}
Our goal in this paper is to establish a robust methodological and physical framework for characterizing filaments over cosmic history, which can serve as a foundation for their use in cosmological studies.
We employ \texttt{DisPerSE} to identify filaments from the \textsc{AbacusSummit} simulation suite, using a fixed halo tracer number density of $5.2\times10^{-3}$ cMpc$^{-3}$. We then investigate how the length, width and linear mass density of the filaments evolve with redshift, from $z=2.5$ to $0.2$. The resulting filament catalog, spanning a volume of (2~cGpc/$h$)$^3$, is the largest to date and has been tested to ensure its topological robustness and physical relevance.

We examine the methodological choices involved in constructing filament catalogs and the systematics arising from these choices. When identifying filaments from a set of tracers with constant number density across redshifts, we find that the resulting filaments depend strongly on two key factors: (i) how faithfully the tracer topology captures the underlying mass density field and (ii) the persistence threshold.
We address the first through a mass-weighting procedure, which brings the topological maxima into better agreement with the most massive halos, i.e. the nodes of the cosmic web.  
For the second, we calibrate the persistence based on purity and completeness, and introduce a novel uniqueness ratio to quantify the balance between overlapping halos which share a maxima, and single halos containing multiple maxima. 
Together, these steps allow us to study filament evolution in relation to the underlying matter evolution, rather than purely topological evolution, which need not trace the same structures. 

We analyze the filaments at each redshift, focusing on the evolution of the filament length function, linear mass density function and relationships between their properties.
Our main conclusions are as follows:
\begin{itemize}
    \item \textbf{A characteristic maximal length - } Cosmic filaments in $\Lambda$CDM reach characteristic maximum lengths of $\sim$~300~cMpc/$h$. Resolving these structures requires simulation volumes $\gtrsim$ ($1$\,cGpc/$h$)$^3$. 
    
    \item \textbf{Length function evolution - }
    The abundance of filaments shorter than $\sim$ 100\,cMpc/$h$ is nearly constant across redshift, increasing by less than 0.2 dex between $z=2.5$ and $z=0.2$. In contrast, the abundance of longer filaments exhibits a more pronounced redshift dependence: it increases from $z=2.5$ to $z=1.4$, remains approximately constant between $z=1.4$ and $z=0.5$, and decreases again at $z<0.5$ (Fig.~\ref{fig:lengthfunc_weighted}).
    
    \item \textbf{Linear mass density evolution -} Filaments become more massive over time, with typical linear mass densities of $\sim10^{12}~\rm{M}_\odot/$cMpc at $z=2.5$ and of  $\sim 10^{13}~\rm{M}_\odot/$cMpc at $z=0.2$ (Fig.~\ref{fig:linemass_zevol}). This mass gain cannot be solely attributed to an increase in their width; our results imply that there must be additional accretion from the filament surroundings feeding the filament growth. 

    \item \textbf{Diffuse matter vs. halos - } Filaments contain 60-70\% of diffuse matter that is not bound to halos (Fig.~\ref{fig:DM_vs_halos}), potentially making it challenging for observational studies to infer filamentary properties from halo (or galaxy) tracers alone. However, we find that the linear mass density as inferred from halos, $\Lambda_{\rm{h}}$, remains a good proxy for that estimated from all matter $\Lambda_{\rm{M}}$, with an average Pearson correlation coefficient of 0.92.
    
    \item \textbf{Filament diversity - } Filaments grouped by their linear mass density, $\Lambda$, show clear differences in properties such as their length and the halo masses to which they are connected; these trends instead disappear when filaments are grouped by their length (Fig.~\ref{fig:binned_stats}).
    We find that high-$\Lambda$ filaments are, on average, shorter and connected to more massive halos, whereas low-$\Lambda$ filaments are longer and connected to less massive halos.
    
    \item \textbf{Universal $\Lambda$-$M_{\rm{h}}$ relation - } Filament linear mass density and node halo mass are closely related; the highest $\Lambda$ filaments are only connected to the most massive halos. This relationship is redshift independent, demonstrating that filaments co-evolve with their node halos, and we quantify it with a universal power law relation (Fig.~\ref{fig:linemass_nodemass_scaling}).

\end{itemize}

The evolution of filament properties that we present in this paper provides a characterization of filaments across previously unexplored scales, highlighting the importance of studies in large cosmological simulations $>$(1~cGpc/$h$)$^3$. We identify several areas for follow up that will help us to more readily enable the use of filaments as cosmic probes. The filament catalog that we have constructed in this work provides an ideal dataset for future analyses, thus providing a foundation for improving our understanding of filament evolution and formation in a cosmological context.

\begin{acknowledgments}
W.F.W would like to thank Clotilde Laigle for sharing scripts to aid the mass weighting step, Boryana Hadzhiyska and Lehman Garrison for sharing data to help with the comparison of halo finder outputs, and Nir Mandelker for useful discussions regarding the halo filament connection. W.F.W and L.L-S acknowledge support by the Deutsche Forschungsgemeinschaft (DFG, German Research Foundation) under Germany’s Excellence Strategy – EXC 2121 ``Quantum Universe“ – 390833306. 
\textbf{AI statement:} AI assistants (ChatGPT, OpenAI and Claude Opus 5.5, Anthropic) were used to aid the formatting of select figures, the optimisation of compute memory, and debugging. The authors have checked outputs and take full responsibility for the results presented in this paper.
\textbf{Author contributions:} \textbf{W.F.W}: conceptualization; methodology; formal analysis; investigation; interpretation; validation; visualization; writing - original draft, review \& editing, \textbf{L.L-S} \& \textbf{D.G-E}: conceptualization; methodology; investigation; interpretation; writing - review \& editing; supervision.
\end{acknowledgments}

\section{Appendixes}

\appendix
\section{\label{ap:alt_results}Length function from an unweighted density field}
\begin{figure*}
    \centering
    \includegraphics[width=0.8\linewidth]{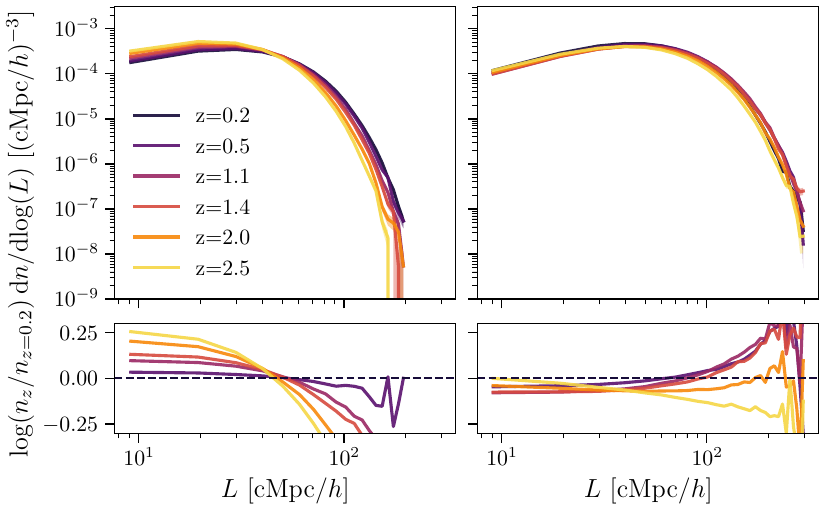}
    \caption{A comparison of filament length functions derived without mass weighting (left), and with mass weighting (right). The upper panels show the filament length functions from $z=0.2$ to $2.5$, indicated by different colors. Poisson uncertainties are shown as shaded bands and the lower panels show the relative fractional difference between the length functions at $z$ compared to $z=0.2$.  }
    \label{fig:lengthfunc_comparision}
\end{figure*}

In Sec.~\ref{sec:build} we showed that the distribution of filaments derived from a purely topological field and those derived from the mass density field are not the same. We now show that not only can their spatial distributions differ, but also their properties; in this example, we study the evolution of the length function. 

We compute the filament length function using the filament skeletons derived from the unweighted tessellation from $z=2.5$ to $z=0.2$. We show the results for the unweighted case in the left of Fig.~\ref{fig:lengthfunc_comparision}, beside the weighted version (right) for comparison. The upper panels show the length functions, with Poisson uncertainties as shaded bands, and the lower panels show the relative fractional differences of the length functions at each redshift to that at $z=0.2$. We keep only filaments above 4 cMpc/$h$ as done for the main analysis, but we do not implement the contrast criterion described in Sec.~\ref{subsec:linearmass} due to the lack of linear mass density values for the unweighted skeleton. For this reason, there are more filaments at $z=2.5$ in the unweighted case than seen in Fig.~\ref{fig:lengthfunc_weighted}. Since filaments are less well defined at earlier times, our resolution cut impacts higher redshifts more. Aside from this difference, the length function from the weighted case shows qualitatively the same evolution as shown in Sec.~\ref{subsec:lengthfunc}.

The length function from the unweighted case (Fig.~\ref{fig:lengthfunc_comparision}, left) exhibits a different redshift dependence from the mass-weighted case: towards later times, the abundance of long filaments increases, while that of short filaments decreases. The transition between these two trends occurs at $L\sim 40~\mathrm{cMpc}/h$. This redshift evolution can be understood in terms of a selection bias. Fig.~\ref{fig:halo_densities} shows that, selecting the $N_{\rm{tr}}$ most massive tracers without weighting, leads to a counterintuitive redshift evolution of the tracer density field relative to the underlying mass density field. The tracer density field is more homogeneous at later times which gives rise to a relatively greater abundance of long filaments. We also identify fewer filaments towards late times, opposite to the mass weighted case, which can be explained by the fact that a more homogenous field results in fewer CPmax.

This analysis has shown that although both weighted and unweighted filament extractions used the same filament finder and tracer type, and both were calibrated, they result in different interpretations of the filament length function. It is therefore critical to perform robustness checks and to examine the calibration results so that unphysical skeletons are identified and corrected for effectively.

\section{\label{ap:contrast}Contrast criterion calibration}
\begin{figure*}
    \centering
    \includegraphics[width=\linewidth]{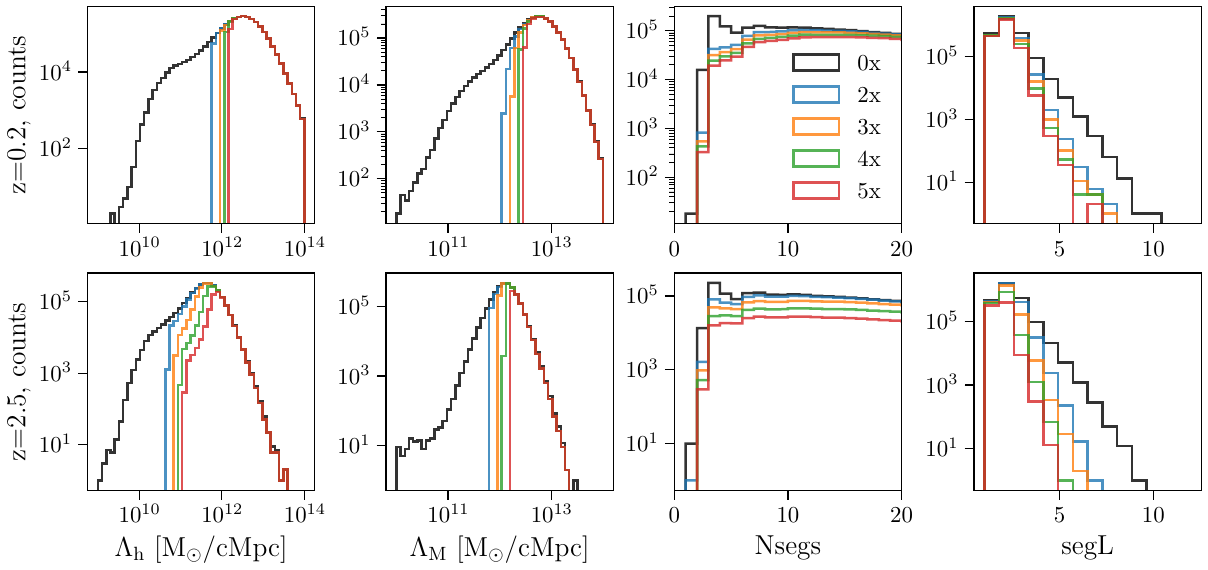}
    \caption{Histograms showing the impact of different contrast criteria thresholds, indicated by different colors, on the filament population properties. The upper and lower panels show the results at $z=0.2$ and $z=2.5$, respectively.}
    \label{fig:cut_comparison}
\end{figure*}

When estimating the linear mass density of a filament, we require that a filament is sufficiently resolved with respect to the background. We do this by comparing each filament's $\Lambda$ to $\Lambda_{\rm{bkg}}$ (Eq.\ref{eq:lambda_bkg}). We investigate four possible thresholds, corresponding to $2$, $3$, $4$ and $5,\Lambda_{\rm bkg}$, and examine the properties of the filaments removed at each threshold. From left to right, Fig.~\ref{fig:cut_comparison} shows the resulting number of segments, $\rm{Nsegs}$, average segment length, $\rm{segL}$, $\Lambda_{\rm{h}}$ and $\Lambda_{\rm{M}}$. The upper and lower panels show the results at $z=0.2$ and $z=2.5$, respectively. Different colors indicate different thresholds.

By definition, filaments with low values of either $\Lambda_{\rm{h}}$ or $\Lambda_{\rm{M}}$ are removed first, in order of increasing contrast factor; this can be seen in the panels on the left half of Fig.~\ref{fig:cut_comparison} (columns 1 and 2). We find that these filaments also tend to have fewer segments (column 3) and higher average segment lengths (column 4) , meaning that they are poorly sampled. This validates their removal from our catalog.

To select an optimal value for the contrast factor, we consider the number of segments that a filament has. Structures with only one segment are not well defined between their end points, so we disregard these. A contrast threshold of 3 is the lowest which completely removes these single segment filaments for both redshifts. We therefore choose a contrast threshold of 3 for our criteria, as stated in the main text in Sec.~\ref{subsec:linearmass}. The percentage of filaments remaining after this cut is 92\% at $z=0.2$ and 70\% at $z=2.5$.

\section{\label{ap:linear_mass_density}Linear mass density systematics}
\begin{figure}
    \centering
    \includegraphics[width=0.95\linewidth]{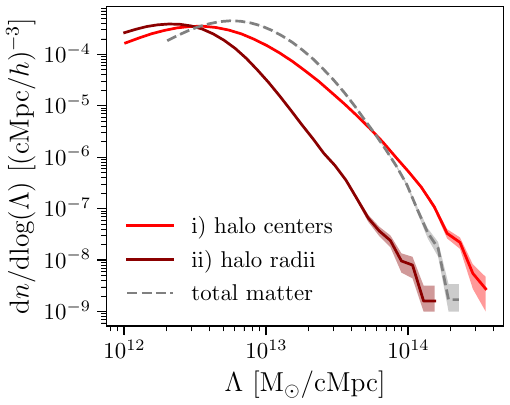}
    \caption{Linear mass density functions at $z=0.2$ computed using two different criteria for assigning halo mass to filaments: including the full halo mass if (i) the halo centre lies within the filament boundary (red) or (ii) the entire halo lies within the filament boundary (brown). The total matter linear mass density function, $\Lambda_{\rm M}$, is shown by the grey dashed line.}
    \label{fig:compare_halo_counting}
\end{figure}

We compare the linear mass density functions obtained using two different criteria for assigning halo mass to filaments: i) include a halo's mass if its center lies within the filament radius (as used in the main analysis and in Fig.~\ref{fig:linemass_zevol}) and ii) include a halo's mass if its entire radius lies within the filament radius. In Fig.~\ref{fig:compare_halo_counting}, we show the linear mass density function at $z=0.2$ using the two different methods. As a reference point and for comparison, we also show the $\Lambda_{\rm{M}}$ function as a dashed grey curve.

We find that method i) broadens the linear mass density function at the high $\Lambda$ end, crossing over the $\Lambda_{\rm{M}}$ function, unlike for method ii) which remains to the left of the total matter curve. This trend can be explained by considering firstly that more massive halos contribute more mass to a filament (and therefore also to higher linear mass densities). Higher mass halos also typically have larger radii. When using method i), matter within a halo that extends beyond the filament boundary is still counted towards the total mass of a filament, while not being counted when computing $\Lambda_{\rm{M}}$. When using method ii) any halo which extends beyond the boundary of a filament is excluded, and with it, matter that is part of the halo but also resides inside the filament. With i), we systematically overestimate the mass and with ii), we systematically underestimate the mass. The higher $\Lambda$ end is impacted more by this effect because massive halos have radii comparable to that of the filaments. For example, halos with $\rm{M}_h$ $> 10^{14}~\rm{M}_{\odot}$/$h$ have a median radius $>$ 1.5 cMpc/$h$, which is the largest filament radius we use, so for ii) they are all excluded from the mass computation.  

When radii are unavailable or difficult to obtain, as may be the case in observations, option i) provides a more practical way to estimate $\Lambda$. We therefore adopt this method in Fig.~\ref{fig:linemass_zevol}.


\bibliographystyle{apsrev4-2-trunc}
\bibliography{main} 

@PREAMBLE{
 "\providecommand{\noopsort}[1]{}" 
 # "\providecommand{\singleletter}[1]{#1}%" 
}

@ARTICLE{GalarragaEspinosa2024,
       author = {{Gal{\'a}rraga-Espinosa}, Daniela and {Cadiou}, Corentin and {Gouin}, C{\'e}line and {White}, Simon D.~M. and {Springel}, Volker and {Pakmor}, R{\"u}diger and {Hadzhiyska}, Boryana and {Bose}, Sownak and {Ferlito}, Fulvio and {Hernquist}, Lars and {Kannan}, Rahul and {Barrera}, Monica and {Maria Delgado}, Ana and {Hern{\'a}ndez-Aguayo}, C{\'e}sar},
        title = "{Evolution of cosmic filaments in the MTNG simulation}",
      journal = {\aap},
         year = 2024,
        month = apr,
       volume = {684},
          eid = {A63},
        pages = {A63},
          doi = {10.1051/0004-6361/202347982},
archivePrefix = {arXiv},
       eprint = {2309.08659},
 primaryClass = {astro-ph.CO},
       adsurl = {https://ui.adsabs.harvard.edu/abs/2024A&A...684A..63G}
}

@ARTICLE{GalarragaEspinosa2022,
       author = {{Gal{\'a}rraga-Espinosa}, Daniela and {Langer}, Mathieu and {Aghanim}, Nabila},
        title = "{Relative distribution of dark matter, gas, and stars around cosmic filaments in the IllustrisTNG simulation}",
      journal = {\aap},
         year = 2022,
        month = may,
       volume = {661},
          eid = {A115},
        pages = {A115},
          doi = {10.1051/0004-6361/202141974},
archivePrefix = {arXiv},
       eprint = {2109.06198},
 primaryClass = {astro-ph.CO},
       adsurl = {https://ui.adsabs.harvard.edu/abs/2022A&A...661A.115G}
}

@ARTICLE{GalarragaEspinosa2021,
       author = {{Gal{\'a}rraga-Espinosa}, Daniela and {Aghanim}, Nabila and {Langer}, Mathieu and {Tanimura}, Hideki},
        title = "{Properties of gas phases around cosmic filaments at z = 0 in the IllustrisTNG simulation}",
      journal = {\aap},
         year = 2021,
        month = may,
       volume = {649},
          eid = {A117},
        pages = {A117},
          doi = {10.1051/0004-6361/202039781},
archivePrefix = {arXiv},
       eprint = {2010.15139},
 primaryClass = {astro-ph.CO},
       adsurl = {https://ui.adsabs.harvard.edu/abs/2021A&A...649A.117G}
}

@ARTICLE{Libeskind2018,
       author = {{Libeskind}, Noam I. and {van de Weygaert}, Rien and {Cautun}, Marius and {Falck}, Bridget and {Tempel}, Elmo and {Abel}, Tom and {Alpaslan}, Mehmet and {Arag{\'o}n-Calvo}, Miguel A. and {Forero-Romero}, Jaime E. and {Gonzalez}, Roberto and {Gottl{\"o}ber}, Stefan and {Hahn}, Oliver and {Hellwing}, Wojciech A. and {Hoffman}, Yehuda and {Jones}, Bernard J.~T. and {Kitaura}, Francisco and {Knebe}, Alexander and {Manti}, Serena and {Neyrinck}, Mark and {Nuza}, Sebasti{\'a}n E. and {Padilla}, Nelson and {Platen}, Erwin and {Ramachandra}, Nesar and {Robotham}, Aaron and {Saar}, Enn and {Shandarin}, Sergei and {Steinmetz}, Matthias and {Stoica}, Radu S. and {Sousbie}, Thierry and {Yepes}, Gustavo},
        title = "{Tracing the cosmic web}",
      journal = {\mnras},
         year = 2018,
        month = jan,
       volume = {473},
       number = {1},
        pages = {1195-1217},
          doi = {10.1093/mnras/stx1976},
archivePrefix = {arXiv},
       eprint = {1705.03021},
 primaryClass = {astro-ph.CO},
       adsurl = {https://ui.adsabs.harvard.edu/abs/2018MNRAS.473.1195L}
}

@ARTICLE{Ramsoy2021,
       author = {{Rams{\o}y}, Marius and {Slyz}, Adrianne and {Devriendt}, Julien and {Laigle}, Clotilde and {Dubois}, Yohan},
        title = "{Rivers of gas - I. Unveiling the properties of high redshift filaments}",
      journal = {\mnras},
         year = 2021,
        month = mar,
       volume = {502},
       number = {1},
        pages = {351-368},
          doi = {10.1093/mnras/stab015},
archivePrefix = {arXiv},
       eprint = {2101.00844},
 primaryClass = {astro-ph.GA},
       adsurl = {https://ui.adsabs.harvard.edu/abs/2021MNRAS.502..351R}
}

@ARTICLE{Tanimura2020,
       author = {{Tanimura}, H. and {Aghanim}, N. and {Bonjean}, V. and {Malavasi}, N. and {Douspis}, M.},
        title = "{Density and temperature of cosmic-web filaments on scales of tens of megaparsecs}",
      journal = {\aap},
         year = 2020,
        month = may,
       volume = {637},
          eid = {A41},
        pages = {A41},
          doi = {10.1051/0004-6361/201937158},
archivePrefix = {arXiv},
       eprint = {1911.09706},
 primaryClass = {astro-ph.CO},
       adsurl = {https://ui.adsabs.harvard.edu/abs/2020A&A...637A..41T}
}

@ARTICLE{Zhang2024,
       author = {{Zhang}, Youcai and {Guo}, Hong and {Yang}, Xiaohu and {Wang}, Peng},
        title = "{Statistical properties of filaments in the cosmic web}",
      journal = {\mnras},
         year = 2024,
        month = sep,
       volume = {533},
       number = {1},
        pages = {1048-1058},
          doi = {10.1093/mnras/stae1914},
archivePrefix = {arXiv},
       eprint = {2408.03083},
 primaryClass = {astro-ph.CO},
       adsurl = {https://ui.adsabs.harvard.edu/abs/2024MNRAS.533.1048Z}
}

@ARTICLE{Sunseri2025,
       author = {{Sunseri}, James and {Bayer}, Adrian E. and {Liu}, Jia},
        title = "{Power of the cosmic web}",
      journal = {\prd},
         year = 2025,
        month = sep,
       volume = {112},
       number = {6},
          eid = {063516},
        pages = {063516},
          doi = {10.1103/grx3-hj7w},
archivePrefix = {arXiv},
       eprint = {2503.11778},
 primaryClass = {astro-ph.CO},
       adsurl = {https://ui.adsabs.harvard.edu/abs/2025PhRvD.112f3516S}
}

@ARTICLE{Bonnaire2022,
       author = {{Bonnaire}, Tony and {Aghanim}, Nabila and {Kuruvilla}, Joseph and {Decelle}, Aur{\'e}lien},
        title = "{Cosmology with cosmic web environments. I. Real-space power spectra}",
      journal = {\aap},
         year = 2022,
        month = may,
       volume = {661},
          eid = {A146},
        pages = {A146},
          doi = {10.1051/0004-6361/202142852},
archivePrefix = {arXiv},
       eprint = {2112.03926},
 primaryClass = {astro-ph.CO},
       adsurl = {https://ui.adsabs.harvard.edu/abs/2022A&A...661A.146B}
}

@ARTICLE{Bonnaire2023,
       author = {{Bonnaire}, Tony and {Kuruvilla}, Joseph and {Aghanim}, Nabila and {Decelle}, Aur{\'e}lien},
        title = "{Cosmology with cosmic web environments. II. Redshift-space auto and cross-power spectra}",
      journal = {\aap},
         year = 2023,
        month = jun,
       volume = {674},
          eid = {A150},
        pages = {A150},
          doi = {10.1051/0004-6361/202245626},
archivePrefix = {arXiv},
       eprint = {2212.06838},
 primaryClass = {astro-ph.CO},
       adsurl = {https://ui.adsabs.harvard.edu/abs/2023A&A...674A.150B}
}

@ARTICLE{Feldbrugge2025,
       author = {{Feldbrugge}, Job and {van de Weygaert}, Rien},
        title = "{What makes a cosmic filament? The dynamical origin and identity of filaments {\textendash} I. Fundamentals in 2D}",
      journal = {\mnras},
         year = 2025,
        month = may,
       volume = {539},
       number = {2},
        pages = {873-901},
          doi = {10.1093/mnras/staf536},
archivePrefix = {arXiv},
       eprint = {2405.20475},
 primaryClass = {astro-ph.CO},
       adsurl = {https://ui.adsabs.harvard.edu/abs/2025MNRAS.539..873F}
}

@ARTICLE{Wang2024,
       author = {{Wang}, Wei and {Wang}, Peng and {Guo}, Hong and {Kang}, Xi and {Libeskind}, Noam I. and {Gal{\'a}rraga-Espinosa}, Daniela and {Springel}, Volker and {Kannan}, Rahul and {Hernquist}, Lars and {Pakmor}, R{\"u}diger and {Yu}, Hao-Ran and {Bose}, Sownak and {Guo}, Quan and {Yu}, Luo and {Hern{\'a}ndez-Aguayo}, C{\'e}sar},
        title = "{The boundary of cosmic filaments}",
      journal = {\mnras},
         year = 2024,
        month = aug,
       volume = {532},
       number = {4},
        pages = {4604-4615},
          doi = {10.1093/mnras/stae1801},
archivePrefix = {arXiv},
       eprint = {2402.11678},
 primaryClass = {astro-ph.CO},
       adsurl = {https://ui.adsabs.harvard.edu/abs/2024MNRAS.532.4604W}
}

@ARTICLE{Cautun2014,
       author = {{Cautun}, Marius and {van de Weygaert}, Rien and {Jones}, Bernard J.~T. and {Frenk}, Carlos S.},
        title = "{Evolution of the cosmic web}",
      journal = {\mnras},
         year = 2014,
        month = jul,
       volume = {441},
       number = {4},
        pages = {2923-2973},
          doi = {10.1093/mnras/stu768},
archivePrefix = {arXiv},
       eprint = {1401.7866},
 primaryClass = {astro-ph.CO},
       adsurl = {https://ui.adsabs.harvard.edu/abs/2014MNRAS.441.2923C}
}

@ARTICLE{Wu2025,
       author = {{Wu}, Ziyong and {Luo}, Yu and {Wang}, Wei and {Kang}, Xi and {Cen}, Renyue},
        title = "{Cosmological imprints in the filament with DisPerSE}",
      journal = {\mnras},
         year = 2025,
        month = apr,
       volume = {538},
       number = {2},
        pages = {830-843},
          doi = {10.1093/mnras/stae2476},
archivePrefix = {arXiv},
       eprint = {2402.15712},
 primaryClass = {astro-ph.CO},
       adsurl = {https://ui.adsabs.harvard.edu/abs/2025MNRAS.538..830W}
}

@ARTICLE{COMPASO,
       author = {{Hadzhiyska}, Boryana and {Eisenstein}, Daniel and {Bose}, Sownak and {Garrison}, Lehman H. and {Maksimova}, Nina},
        title = "{COMPASO: A new halo finder for competitive assignment to spherical overdensities}",
      journal = {\mnras},
         year = 2022,
        month = jan,
       volume = {509},
       number = {1},
        pages = {501-521},
          doi = {10.1093/mnras/stab2980},
archivePrefix = {arXiv},
       eprint = {2110.11408},
 primaryClass = {astro-ph.CO},
       adsurl = {https://ui.adsabs.harvard.edu/abs/2022MNRAS.509..501H}
}

@ARTICLE{ABACUSSUMMIT,
       author = {{Maksimova}, Nina A. and {Garrison}, Lehman H. and {Eisenstein}, Daniel J. and {Hadzhiyska}, Boryana and {Bose}, Sownak and {Satterthwaite}, Thomas P.},
        title = "{ABACUSSUMMIT: a massive set of high-accuracy, high-resolution N-body simulations}",
      journal = {\mnras},
         year = 2021,
        month = dec,
       volume = {508},
       number = {3},
        pages = {4017-4037},
          doi = {10.1093/mnras/stab2484},
archivePrefix = {arXiv},
       eprint = {2110.11398},
 primaryClass = {astro-ph.CO},
       adsurl = {https://ui.adsabs.harvard.edu/abs/2021MNRAS.508.4017M}
}

@ARTICLE{Maleubre2024,
       author = {{Maleubre}, Sara and {Eisenstein}, Daniel J. and {Garrison}, Lehman H. and {Joyce}, Michael},
        title = "{Convergence of halo statistics: code comparison between ROCKSTAR and COMPASO using scale-free simulations}",
      journal = {\mnras},
         year = 2024,
        month = jan,
       volume = {527},
       number = {3},
        pages = {5603-5615},
          doi = {10.1093/mnras/stad3569},
archivePrefix = {arXiv},
       eprint = {2308.00438},
 primaryClass = {astro-ph.CO},
       adsurl = {https://ui.adsabs.harvard.edu/abs/2024MNRAS.527.5603M}
}

@software{DISPERSE_code,
       author = {{Sousbie}, Thierry},
        title = "{DisPerSE: Discrete Persistent Structures Extractor}",
 howpublished = {Astrophysics Source Code Library, record ascl:1302.015},
         year = 2013,
        month = feb,
          eid = {ascl:1302.015},
archivePrefix = {ascl},
       eprint = {1302.015},
       adsurl = {https://ui.adsabs.harvard.edu/abs/2013ascl.soft02015S}
}

@ARTICLE{Disperse1,
       author = {{Sousbie}, T.},
        title = "{The persistent cosmic web and its filamentary structure - I. Theory and implementation}",
      journal = {\mnras},
         year = 2011,
        month = jun,
       volume = {414},
       number = {1},
        pages = {350-383},
          doi = {10.1111/j.1365-2966.2011.18394.x},
archivePrefix = {arXiv},
       eprint = {1009.4015},
 primaryClass = {astro-ph.CO},
       adsurl = {https://ui.adsabs.harvard.edu/abs/2011MNRAS.414..350S}
}

@ARTICLE{Disperse2,
       author = {{Sousbie}, T. and {Pichon}, C. and {Kawahara}, H.},
        title = "{The persistent cosmic web and its filamentary structure - II. Illustrations}",
      journal = {\mnras},
         year = 2011,
        month = jun,
       volume = {414},
       number = {1},
        pages = {384-403},
          doi = {10.1111/j.1365-2966.2011.18395.x},
archivePrefix = {arXiv},
       eprint = {1009.4014},
 primaryClass = {astro-ph.CO},
       adsurl = {https://ui.adsabs.harvard.edu/abs/2011MNRAS.414..384S}
}

@ARTICLE{GalarragaEspinosa2020,
       author = {{Gal{\'a}rraga-Espinosa}, Daniela and {Aghanim}, Nabila and {Langer}, Mathieu and {Gouin}, C{\'e}line and {Malavasi}, Nicola},
        title = "{Populations of filaments from the distribution of galaxies in numerical simulations}",
      journal = {\aap},
         year = 2020,
        month = sep,
       volume = {641},
          eid = {A173},
        pages = {A173},
          doi = {10.1051/0004-6361/202037986},
archivePrefix = {arXiv},
       eprint = {2003.09697},
 primaryClass = {astro-ph.CO},
       adsurl = {https://ui.adsabs.harvard.edu/abs/2020A&A...641A.173G}
}

@ARTICLE{Malavasi2020,
       author = {{Malavasi}, Nicola and {Aghanim}, Nabila and {Tanimura}, Hideki and {Bonjean}, Victor and {Douspis}, Marian},
        title = "{Like a spider in its web: a study of the large-scale structure around the Coma cluster}",
      journal = {\aap},
         year = 2020,
        month = feb,
       volume = {634},
          eid = {A30},
        pages = {A30},
          doi = {10.1051/0004-6361/201936629},
archivePrefix = {arXiv},
       eprint = {1910.11879},
 primaryClass = {astro-ph.CO},
       adsurl = {https://ui.adsabs.harvard.edu/abs/2020A&A...634A..30M}
}

@ARTICLE{Yang2025,
       author = {{Yang}, Qi-Rui and {Zhu}, Weishan and {Yu}, Guang-Yao and {Mo}, Jian-Feng and {Zheng}, Yi and {Feng}, Long-Long},
        title = "{On the Width and Profiles of Cosmic Filaments}",
      journal = {\apj},
         year = 2025,
        month = aug,
       volume = {989},
       number = {2},
          eid = {187},
        pages = {187},
          doi = {10.3847/1538-4357/adeca3},
archivePrefix = {arXiv},
       eprint = {2507.02476},
 primaryClass = {astro-ph.CO},
       adsurl = {https://ui.adsabs.harvard.edu/abs/2025ApJ...989..187Y}
}

@ARTICLE{Bond1996,
       author = {{Bond}, J. Richard and {Kofman}, Lev and {Pogosyan}, Dmitry},
        title = "{How filaments of galaxies are woven into the cosmic web}",
      journal = {\nat},
         year = 1996,
        month = apr,
       volume = {380},
       number = {6575},
        pages = {603-606},
          doi = {10.1038/380603a0},
archivePrefix = {arXiv},
       eprint = {astro-ph/9512141},
 primaryClass = {astro-ph},
       adsurl = {https://ui.adsabs.harvard.edu/abs/1996Natur.380..603B}
}

@article{AragonCalvo2010,
       author = {{Arag{\'o}n-Calvo}, Miguel A. and {van de Weygaert}, Rien and
         {Jones}, Bernard J.~T.},
        title = "{Multiscale phenomenology of the cosmic web}",
      journal = {\mnras},
         year = "2010",
        month = "Nov",
       volume = {408},
       number = {4},
        pages = {2163-2187},
          doi = {10.1111/j.1365-2966.2010.17263.x},
archivePrefix = {arXiv},
       eprint = {1007.0742},
 primaryClass = {astro-ph.CO},
       adsurl = {https://ui.adsabs.harvard.edu/abs/2010MNRAS.408.2163A}
}

@ARTICLE{Kuchner2020,
       author = {{Kuchner}, Ulrike and {Arag{\'o}n-Salamanca}, Alfonso and {Pearce}, Frazer R. and {Gray}, Meghan E. and {Rost}, Agust{\'\i}n and {Mu}, Chunliang and {Welker}, Charlotte and {Cui}, Weiguang and {Haggar}, Roan and {Laigle}, Clotilde and {Knebe}, Alexander and {Kraljic}, Katarina and {Sarron}, Florian and {Yepes}, Gustavo},
        title = "{Mapping and characterization of cosmic filaments in galaxy cluster outskirts: strategies and forecasts for observations from simulations}",
      journal = {\mnras},
         year = 2020,
        month = jun,
       volume = {494},
       number = {4},
        pages = {5473-5491},
          doi = {10.1093/mnras/staa1083},
archivePrefix = {arXiv},
       eprint = {2004.08408},
 primaryClass = {astro-ph.GA},
       adsurl = {https://ui.adsabs.harvard.edu/abs/2020MNRAS.494.5473K}
}

@ARTICLE{ROCKSTAR,
       author = {{Behroozi}, Peter S. and {Wechsler}, Risa H. and {Wu}, Hao-Yi},
        title = "{The ROCKSTAR Phase-space Temporal Halo Finder and the Velocity Offsets of Cluster Cores}",
      journal = {\apj},
         year = 2013,
        month = jan,
       volume = {762},
       number = {2},
          eid = {109},
        pages = {109},
          doi = {10.1088/0004-637X/762/2/109},
archivePrefix = {arXiv},
       eprint = {1110.4372},
 primaryClass = {astro-ph.CO},
       adsurl = {https://ui.adsabs.harvard.edu/abs/2013ApJ...762..109B}
}

@ARTICLE{Boldrini2025,
       author = {{Boldrini}, Pierre and {Laigle}, Clotilde},
        title = "{Distinguishing dark matter theories with the cosmic web and next-generation surveys: I. An alternative theory of gravity}",
      journal = {\aap},
         year = 2025,
        month = aug,
       volume = {700},
          eid = {A182},
        pages = {A182},
          doi = {10.1051/0004-6361/202452238},
archivePrefix = {arXiv},
       eprint = {2402.04837},
 primaryClass = {astro-ph.CO},
       adsurl = {https://ui.adsabs.harvard.edu/abs/2025A&A...700A.182B}
}

@ARTICLE{Schaap2000,
       author = {{Schaap}, W.~E. and {van de Weygaert}, R.},
        title = "{Continuous fields and discrete samples: reconstruction through Delaunay tessellations}",
      journal = {\aap},
         year = 2000,
        month = nov,
       volume = {363},
        pages = {L29-L32},
          doi = {10.48550/arXiv.astro-ph/0011007},
archivePrefix = {arXiv},
       eprint = {astro-ph/0011007},
 primaryClass = {astro-ph},
       adsurl = {https://ui.adsabs.harvard.edu/abs/2000A&A...363L..29S}
}

@PHDTHESIS{Schaap2007_DTFE,
       author = {{Schaap}, W.~E.},
        title = "{DTFE: the Delaunay Tessellation Field Estimator}",
       school = {University of Groningen, Kapteyn Astronomical Institute},
         year = 2007,
        month = jan,
       adsurl = {https://ui.adsabs.harvard.edu/abs/2007PhDT.......433S}
}

@ARTICLE{Jhee2026,
       author = {{Jhee}, Hannah and {Song}, Hyunmi and {Laigle}, Clotilde and {Pichon}, Christophe and {Cadiou}, Corentin and {Choi}, Ena},
        title = "{The impact of evolving cosmic filaments on mass and spin evolution of dark matter halos}",
      journal = {arXiv e-prints},
         year = 2026,
        month = jun,
          eid = {arXiv:2606.19443},
        pages = {arXiv:2606.19443},
          doi = {10.48550/arXiv.2606.19443},
archivePrefix = {arXiv},
       eprint = {2606.19443},
 primaryClass = {astro-ph.CO},
       adsurl = {https://ui.adsabs.harvard.edu/abs/2026arXiv260619443J}
}

@ARTICLE{Lu2024,
       author = {{Lu}, Yue Samuel and {Mandelker}, Nir and {Oh}, Siang Peng and {Dekel}, Avishai and {van den Bosch}, Frank C. and {Springel}, Volker and {Nagai}, Daisuke and {van de Voort}, Freeke},
        title = "{The structure and dynamics of massive high-z cosmic-web filaments: three radial zones in filament cross-sections}",
      journal = {\mnras},
         year = 2024,
        month = feb,
       volume = {527},
       number = {4},
        pages = {11256-11287},
          doi = {10.1093/mnras/stad3779},
archivePrefix = {arXiv},
       eprint = {2306.03966},
 primaryClass = {astro-ph.CO},
       adsurl = {https://ui.adsabs.harvard.edu/abs/2024MNRAS.52711256L}
}

@ARTICLE{DESI2024II,
       author = {{Adame}, A.~G. and {Aguilar}, J. and {Ahlen}, S. and {Alam}, S. and {Alexander}, D.~M. and {Alvarez}, M. and {Alves}, O. and {Anand}, A. and {Andrade}, U. and {Armengaud}, E. and {Avila}, S. and {Aviles}, A. and {Awan}, H. and {Bailey}, S. and {Baltay}, C. and {Bault}, A. and {Behera}, J. and {BenZvi}, S. and {Beutler}, F. and {Bianchi}, D. and {Blake}, C. and {Blum}, R. and {Brieden}, S. and {Brodzeller}, A. and {Brooks}, D. and {Brown}, Z. and {Buckley-Geer}, E. and {Burtin}, E. and {Calderon}, R. and {Canning}, R. and {Carnero Rosell}, A. and {Cereskaite}, R. and {Cervantes-Cota}, J.~L. and {Chabanier}, S. and {Chaussidon}, E. and {Chaves-Montero}, J. and {Chen}, S. and {Chen}, X. and {Claybaugh}, T. and {Cole}, S. and {Cuceu}, A. and {Davis}, T.~M. and {Dawson}, K. and {de la Macorra}, A. and {de Mattia}, A. and {Deiosso}, N. and {Demina}, R. and {Dey}, A. and {Dey}, B. and {Ding}, Z. and {Doel}, P. and {Edelstein}, J. and {Eftekharzadeh}, S. and {Eisenstein}, D.~J. and {Elliott}, A. and {Fagrelius}, P. and {Fanning}, K. and {Ferraro}, S. and {Ereza}, J. and {Findlay}, N. and {Flaugher}, B. and {Font-Ribera}, A. and {Forero-S{\'a}nchez}, D. and {Forero-Romero}, J.~E. and {Frenk}, C.~S. and {Garcia-Quintero}, C. and {Gazta{\~n}aga}, E. and {Gil-Mar{\'\i}n}, H. and {Gontcho}, S. Gontcho A. and {Gonzalez-Morales}, A.~X. and {Gonzalez-Perez}, V. and {Gordon}, C. and {Green}, D. and {Gruen}, D. and {Gsponer}, R. and {Gutierrez}, G. and {Guy}, J. and {Hadzhiyska}, B. and {Hahn}, C. and {Hanif}, M.~M.~S. and {Herrera-Alcantar}, H.~K. and {Honscheid}, K. and {Hou}, J. and {Howlett}, C. and {Huterer}, D. and {Ir{\v{s}}i{\v{c}}}, V. and {Ishak}, M. and {Juneau}, S. and {Kara{\c{c}}ayl{\i}}, N.~G. and {Kehoe}, R. and {Kent}, S. and {Kirkby}, D. and {Kitaura}, F.-S. and {Kong}, H. and {Kremin}, A. and {Krolewski}, A. and {Lai}, Y. and {Lan}, T.-W. and {Landriau}, M. and {Lang}, D. and {Lasker}, J. and {Le Goff}, J.~M. and {Le Guillou}, L. and {Leauthaud}, A. and {Levi}, M.~E. and {Li}, T.~S. and {Lodha}, K. and {Magneville}, C. and {Manera}, M. and {Margala}, D. and {Martini}, P. and {Maus}, M. and {McDonald}, P. and {Medina-Varela}, L. and {Meisner}, A. and {Mena-Fern{\'a}ndez}, J. and {Miquel}, R. and {Moon}, J. and {Moore}, S. and {Moustakas}, J. and {Mudur}, N. and {Mueller}, E. and {Mu{\~n}oz-Guti{\'e}rrez}, A. and {Myers}, A.~D. and {Nadathur}, S. and {Napolitano}, L. and {Neveux}, R. and {Newman}, J.~A. and {Nguyen}, N.~M. and {Nie}, J. and {Niz}, G. and {Noriega}, H.~E. and {Padmanabhan}, N. and {Paillas}, E. and {Palanque-Delabrouille}, N. and {Pan}, J. and {Penmetsa}, S. and {Percival}, W.~J. and {Pieri}, M.~M. and {Pinon}, M. and {Poppett}, C. and {Porredon}, A. and {Prada}, F. and {P{\'e}rez-Fern{\'a}ndez}, A. and {P{\'e}rez-R{\`a}fols}, I. and {Rabinowitz}, D. and {Raichoor}, A. and {Ram{\'\i}rez-P{\'e}rez}, C. and {Ramirez-Solano}, S. and {Rashkovetskyi}, M. and {Ravoux}, C. and {Rezaie}, M. and {Rich}, J. and {Rocher}, A. and {Rockosi}, C. and {Roe}, N.~A. and {Rosado-Marin}, A. and {Ross}, A.~J. and {Rossi}, G. and {Ruggeri}, R. and {Ruhlmann-Kleider}, V. and {Samushia}, L. and {Sanchez}, E. and {Saulder}, C. and {Schlafly}, E.~F. and {Schlegel}, D. and {Scholte}, D. and {Schubnell}, M. and {Seo}, H. and {Sharples}, R. and {Silber}, J. and {Slosar}, A. and {Smith}, A. and {Sprayberry}, D. and {Tan}, T. and {Tarl{\'e}}, G. and {Trusov}, S. and {Vaisakh}, R. and {Valcin}, D. and {Valdes}, F. and {Vargas-Maga{\~n}a}, M. and {Verde}, L. and {Walther}, M. and {Wang}, B. and {Wang}, M.~S. and {Weaver}, B.~A. and {Weaverdyck}, N. and {Wechsler}, R.~H. and {Weinberg}, D.~H. and {White}, M. and {Wilson}, M.~J. and {Yu}, J. and {Yu}, Y. and {Yuan}, S. and {Y{\`e}che}, C. and {Zaborowski}, E.~A. and {Zarrouk}, P. and {Zhang}, H. and {Zhao}, C. and {Zhao}, R.},
        title = "{DESI 2024 II: sample definitions, characteristics, and two-point clustering statistics}",
      journal = {\jcap},
         year = 2025,
        month = jul,
       volume = {2025},
       number = {7},
          eid = {017},
        pages = {017},
          doi = {10.1088/1475-7516/2025/07/017},
archivePrefix = {arXiv},
       eprint = {2411.12020},
 primaryClass = {astro-ph.CO},
       adsurl = {https://ui.adsabs.harvard.edu/abs/2025JCAP...07..017A}
}

@ARTICLE{Codis2018,
       author = {{Codis}, Sandrine and {Pogosyan}, Dmitri and {Pichon}, Christophe},
        title = "{On the connectivity of the cosmic web: theory and implications for cosmology and galaxy formation}",
      journal = {\mnras},
         year = 2018,
        month = sep,
       volume = {479},
       number = {1},
        pages = {973-993},
          doi = {10.1093/mnras/sty1643},
 primaryClass = {astro-ph.CO},
       adsurl = {https://ui.adsabs.harvard.edu/abs/2018MNRAS.479..973C}
}

@ARTICLE{Garcia-Bellido2026,
       author = {{Garcia-Bellido}, Juan},
        title = "{Information Content of the Cosmic Web}",
      journal = {arXiv e-prints},
         year = 2026,
        month = may,
          eid = {arXiv:2605.21554},
        pages = {arXiv:2605.21554},
          doi = {10.48550/arXiv.2605.21554},
archivePrefix = {arXiv},
       eprint = {2605.21554},
 primaryClass = {astro-ph.CO},
       adsurl = {https://ui.adsabs.harvard.edu/abs/2026arXiv260521554G}
}

@article{Zhu2024, 
 title={Relation between the Local Width and Linear Halo Mass Density of Cosmic Filaments}, volume={967}, ISSN={0004-637X}, DOI={10.3847/1538-4357/ad3e6a}, abstractNote={Large-scale cosmic filaments may have played an important role in shaping the properties of galaxies. Meanwhile, cosmic filaments are believed to harbor a substantial portion of the missing baryons at redshift z < 2. To inspect the role of filaments in these issues, many properties of filaments need to be examined, including their lengths, thicknesses, and density profiles. However, measuring some of these properties poses challenges. This study concentrates on estimating filament width/thickness, investigating potential correlations between the local width of filaments and the properties of dark matter halos within filaments. We find that the local width of filaments generally increases with the mass of dark matter halos embedded in filaments per unit length, roughly following a second-order polynomial, although with notable scatter. We probe and discuss means that may refine our findings. After further verification and improvements, this relation could be applied to filament samples constructed from the observed galaxy distribution, aiding in understanding the roles of cosmic filaments in galaxy evolution and uncovering the missing baryons.}, number={2}, journal={The Astrophysical Journal}, publisher={The American Astronomical Society}, author={Zhu, Weishan and Wang, Tian-Rui and Zhang, Fupeng and Zheng, Yi and Feng, Long-Long}, year={2024}, month=may, pages={141}, language={en} }

@ARTICLE{Xu2026,
       author = {{Xu}, Peng and {Jiang}, Fangzhou and {Hasan}, Farhanul and {Woo}, Joanna and {Hellinger}, Douglas and {Primack}, Joel R. and {Faber}, Sandra M. and {Koo}, David},
        title = "{Universal Dark-matter Density Profiles of Cosmic Filaments}",
      journal = {arXiv e-prints},
         year = 2026,
        month = apr,
          eid = {arXiv:2604.05033},
        pages = {arXiv:2604.05033},
          doi = {10.48550/arXiv.2604.05033},
archivePrefix = {arXiv},
       eprint = {2604.05033},
 primaryClass = {astro-ph.CO},
       adsurl = {https://ui.adsabs.harvard.edu/abs/2026arXiv260405033X}
}

@ARTICLE{SPHEREx,
       author = {{Bock}, James J. and {Aboobaker}, Asad M. and {Adamo}, Joseph and {Akeson}, Rachel and {Alred}, John M. and {Alibay}, Farah and {Ashby}, Matthew L.~N. and {Bach}, Yoonsoo P. and {Bleem}, Lindsey E. and {Bolton}, Douglas and {Braun}, David F. and {Bruton}, Sean and {Bryan}, Sean A. and {Chang}, Tzu-Ching and {Chen}, Shuang-Shuang and {Cheng}, Yun-Ting and {Cheshire}, IV, James R. and {Chiang}, Yi-Kuan and {Choppin de Janvry}, Jean and {Condon}, Samuel and {Cook}, Walter R. and {Cooray}, Asantha and {Crill}, Brendan P. and {Cukierman}, Ari J. and {Dor{\'e}}, Olivier and {Dowell}, C. Darren and {Dubois-Felsmann}, Gregory P. and {Eifler}, Tim and {Everett}, Spencer and {Fabinsky}, Beth E. and {Faisst}, Andreas L. and {Fanson}, James L. and {Farrington}, Allen H. and {Fatahi}, Tamim and {Fazar}, Candice M. and {Feder}, Richard M. and {Frater}, Eric H. and {Grasshorn Gebhardt}, Henry S. and {Giri}, Utkarsh and {Goldina}, Tatiana and {Gorjian}, Varoujan and {Habib}, Salman and {Hart}, William G. and {Heinrich}, Chen and {Hora}, Joseph L. and {Huai}, Zhaoyu and {Hui}, Howard and {Jo}, Young-Soo and {Jeong}, Woong-Seob and {Kang}, Jae Hwan and {Kang}, Miju and {Kecman}, Branislav and {Kim}, Chul-Hwan and {Kim}, Jaeyeong and {Kim}, Minjin and {Kim}, Young-Jun and {Kim}, Yongjung and {Kirkpatrick}, J. Davy and {Kobayashi}, Yosuke and {Korngut}, Phil M. and {Krause}, Elisabeth and {Lee}, Bomee and {Lee}, Ho-Gyu and {Lee}, Jae-Joon and {Lee}, Jeong-Eun and {Lisse}, Carey M. and {Mariani}, Giacomo and {Masters}, Daniel C. and {Mauskopf}, Philip D. and {Melnick}, Gary J. and {Minasyan}, Mary H. and {Mirocha}, Jordan and {Miyasaka}, Hiromasa and {Moore}, Anne and {Moore}, Bradley D. and {Murgia}, Giulia and {Naylor}, Bret J. and {Nelson}, Christina and {Nguyen}, Chi H. and {Nguyen}, Hien T. and {Noh}, Jinyoung K. and {Padin}, Stephen and {Paladini}, Roberta and {Park}, Sung-Joon and {Penanen}, Konstantin I. and {Putnam}, Dustin S. and {Pyo}, Jeonghyun and {Ramachandra}, Nesar and {Ramanathan}, Keshav and {Rustamkulov}, Zafar and {Reiley}, Daniel J. and {Rice}, Eric B. and {Rocca}, Jennifer M. and {Seok}, Ji Yeon and {Smith}, Roger and {Stober}, Jeremy and {Susca}, Sara and {Teplitz}, Harry I. and {Thelen}, Michael P. and {Tolls}, Volker and {Torrini}, Gabriela and {Trangsrud}, Amy R. and {Unwin}, Stephen and {Velicheti}, Phani and {Wang}, Pao-Yu and {Wen}, Robin Y. and {Werner}, Michael W. and {Williams}, Abby E. and {Williamson}, Ross and {Wincentsen}, James and {Windhorst}, Rogier A. and {Yang}, Soung-Chul and {Yang}, Yujin and {Zemcov}, Michael},
        title = "{The SPHEREx Satellite Mission}",
      journal = {\apj},
         year = 2026,
        month = mar,
       volume = {999},
       number = {1},
          eid = {139},
        pages = {139},
          doi = {10.3847/1538-4357/ae2be2},
archivePrefix = {arXiv},
       eprint = {2511.02985},
 primaryClass = {astro-ph.IM},
       adsurl = {https://ui.adsabs.harvard.edu/abs/2026ApJ...999..139B}
}

@ARTICLE{DESI2016,
       author = {{DESI Collaboration} and {Aghamousa}, Amir and {Aguilar}, Jessica and {Ahlen}, Steve and {Alam}, Shadab and {Allen}, Lori E. and {Allende Prieto}, Carlos and {Annis}, James and {Bailey}, Stephen and {Balland}, Christophe and {Ballester}, Otger and {Baltay}, Charles and {Beaufore}, Lucas and {Bebek}, Chris and {Beers}, Timothy C. and {Bell}, Eric F. and {Bernal}, Jos{\'e} Luis and {Besuner}, Robert and {Beutler}, Florian and {Blake}, Chris and {Bleuler}, Hannes and {Blomqvist}, Michael and {Blum}, Robert and {Bolton}, Adam S. and {Briceno}, Cesar and {Brooks}, David and {Brownstein}, Joel R. and {Buckley-Geer}, Elizabeth and {Burden}, Angela and {Burtin}, Etienne and {Busca}, Nicolas G. and {Cahn}, Robert N. and {Cai}, Yan-Chuan and {Cardiel-Sas}, Laia and {Carlberg}, Raymond G. and {Carton}, Pierre-Henri and {Casas}, Ricard and {Castander}, Francisco J. and {Cervantes-Cota}, Jorge L. and {Claybaugh}, Todd M. and {Close}, Madeline and {Coker}, Carl T. and {Cole}, Shaun and {Comparat}, Johan and {Cooper}, Andrew P. and {Cousinou}, M.-C. and {Crocce}, Martin and {Cuby}, Jean-Gabriel and {Cunningham}, Daniel P. and {Davis}, Tamara M. and {Dawson}, Kyle S. and {de la Macorra}, Axel and {De Vicente}, Juan and {Delubac}, Timoth{\'e}e and {Derwent}, Mark and {Dey}, Arjun and {Dhungana}, Govinda and {Ding}, Zhejie and {Doel}, Peter and {Duan}, Yutong T. and {Ealet}, Anne and {Edelstein}, Jerry and {Eftekharzadeh}, Sarah and {Eisenstein}, Daniel J. and {Elliott}, Ann and {Escoffier}, St{\'e}phanie and {Evatt}, Matthew and {Fagrelius}, Parker and {Fan}, Xiaohui and {Fanning}, Kevin and {Farahi}, Arya and {Farihi}, Jay and {Favole}, Ginevra and {Feng}, Yu and {Fernandez}, Enrique and {Findlay}, Joseph R. and {Finkbeiner}, Douglas P. and {Fitzpatrick}, Michael J. and {Flaugher}, Brenna and {Flender}, Samuel and {Font-Ribera}, Andreu and {Forero-Romero}, Jaime E. and {Fosalba}, Pablo and {Frenk}, Carlos S. and {Fumagalli}, Michele and {Gaensicke}, Boris T. and {Gallo}, Giuseppe and {Garcia-Bellido}, Juan and {Gaztanaga}, Enrique and {Pietro Gentile Fusillo}, Nicola and {Gerard}, Terry and {Gershkovich}, Irena and {Giannantonio}, Tommaso and {Gillet}, Denis and {Gonzalez-de-Rivera}, Guillermo and {Gonzalez-Perez}, Violeta and {Gott}, Shelby and {Graur}, Or and {Gutierrez}, Gaston and {Guy}, Julien and {Habib}, Salman and {Heetderks}, Henry and {Heetderks}, Ian and {Heitmann}, Katrin and {Hellwing}, Wojciech A. and {Herrera}, David A. and {Ho}, Shirley and {Holland}, Stephen and {Honscheid}, Klaus and {Huff}, Eric and {Hutchinson}, Timothy A. and {Huterer}, Dragan and {Hwang}, Ho Seong and {Illa Laguna}, Joseph Maria and {Ishikawa}, Yuzo and {Jacobs}, Dianna and {Jeffrey}, Niall and {Jelinsky}, Patrick and {Jennings}, Elise and {Jiang}, Linhua and {Jimenez}, Jorge and {Johnson}, Jennifer and {Joyce}, Richard and {Jullo}, Eric and {Juneau}, St{\'e}phanie and {Kama}, Sami and {Karcher}, Armin and {Karkar}, Sonia and {Kehoe}, Robert and {Kennamer}, Noble and {Kent}, Stephen and {Kilbinger}, Martin and {Kim}, Alex G. and {Kirkby}, David and {Kisner}, Theodore and {Kitanidis}, Ellie and {Kneib}, Jean-Paul and {Koposov}, Sergey and {Kovacs}, Eve and {Koyama}, Kazuya and {Kremin}, Anthony and {Kron}, Richard and {Kronig}, Luzius and {Kueter-Young}, Andrea and {Lacey}, Cedric G. and {Lafever}, Robin and {Lahav}, Ofer and {Lambert}, Andrew and {Lampton}, Michael and {Landriau}, Martin and {Lang}, Dustin and {Lauer}, Tod R. and {Le Goff}, Jean-Marc and {Le Guillou}, Laurent and {Le Van Suu}, Auguste and {Lee}, Jae Hyeon and {Lee}, Su-Jeong and {Leitner}, Daniela and {Lesser}, Michael and {Levi}, Michael E. and {L'Huillier}, Benjamin and {Li}, Baojiu and {Liang}, Ming and {Lin}, Huan and {Linder}, Eric and {Loebman}, Sarah R. and {Luki{\'c}}, Zarija and {Ma}, Jun and {MacCrann}, Niall and {Magneville}, Christophe and {Makarem}, Laleh and {Manera}, Marc and {Manser}, Christopher J. and {Marshall}, Robert and {Martini}, Paul and {Massey}, Richard and {Matheson}, Thomas and {McCauley}, Jeremy and {McDonald}, Patrick and {McGreer}, Ian D. and {Meisner}, Aaron and {Metcalfe}, Nigel and {Miller}, Timothy N. and {Miquel}, Ramon and {Moustakas}, John and {Myers}, Adam and {Naik}, Milind and {Newman}, Jeffrey A. and {Nichol}, Robert C. and {Nicola}, Andrina and {Nicolati da Costa}, Luiz and {Nie}, Jundan and {Niz}, Gustavo and {Norberg}, Peder and {Nord}, Brian and {Norman}, Dara and {Nugent}, Peter and {O'Brien}, Thomas and {Oh}, Minji and {Olsen}, Knut A.~G.},
        title = "{The DESI Experiment Part I: Science,Targeting, and Survey Design}",
      journal = {arXiv e-prints},
         year = 2016,
        month = oct,
          eid = {arXiv:1611.00036},
        pages = {arXiv:1611.00036},
          doi = {10.48550/arXiv.1611.00036},
archivePrefix = {arXiv},
       eprint = {1611.00036},
 primaryClass = {astro-ph.IM},
       adsurl = {https://ui.adsabs.harvard.edu/abs/2016arXiv161100036D}
}

@ARTICLE{LSST2019,
       author = {{Ivezi{\'c}}, {\v{Z}}eljko and {Kahn}, Steven M. and {Tyson}, J. Anthony and {Abel}, Bob and {Acosta}, Emily and {Allsman}, Robyn and {Alonso}, David and {AlSayyad}, Yusra and {Anderson}, Scott F. and {Andrew}, John and {Angel}, James Roger P. and {Angeli}, George Z. and {Ansari}, Reza and {Antilogus}, Pierre and {Araujo}, Constanza and {Armstrong}, Robert and {Arndt}, Kirk T. and {Astier}, Pierre and {Aubourg}, {\'E}ric and {Auza}, Nicole and {Axelrod}, Tim S. and {Bard}, Deborah J. and {Barr}, Jeff D. and {Barrau}, Aurelian and {Bartlett}, James G. and {Bauer}, Amanda E. and {Bauman}, Brian J. and {Baumont}, Sylvain and {Bechtol}, Ellen and {Bechtol}, Keith and {Becker}, Andrew C. and {Becla}, Jacek and {Beldica}, Cristina and {Bellavia}, Steve and {Bianco}, Federica B. and {Biswas}, Rahul and {Blanc}, Guillaume and {Blazek}, Jonathan and {Blandford}, Roger D. and {Bloom}, Josh S. and {Bogart}, Joanne and {Bond}, Tim W. and {Booth}, Michael T. and {Borgland}, Anders W. and {Borne}, Kirk and {Bosch}, James F. and {Boutigny}, Dominique and {Brackett}, Craig A. and {Bradshaw}, Andrew and {Brandt}, William Nielsen and {Brown}, Michael E. and {Bullock}, James S. and {Burchat}, Patricia and {Burke}, David L. and {Cagnoli}, Gianpietro and {Calabrese}, Daniel and {Callahan}, Shawn and {Callen}, Alice L. and {Carlin}, Jeffrey L. and {Carlson}, Erin L. and {Chandrasekharan}, Srinivasan and {Charles-Emerson}, Glenaver and {Chesley}, Steve and {Cheu}, Elliott C. and {Chiang}, Hsin-Fang and {Chiang}, James and {Chirino}, Carol and {Chow}, Derek and {Ciardi}, David R. and {Claver}, Charles F. and {Cohen-Tanugi}, Johann and {Cockrum}, Joseph J. and {Coles}, Rebecca and {Connolly}, Andrew J. and {Cook}, Kem H. and {Cooray}, Asantha and {Covey}, Kevin R. and {Cribbs}, Chris and {Cui}, Wei and {Cutri}, Roc and {Daly}, Philip N. and {Daniel}, Scott F. and {Daruich}, Felipe and {Daubard}, Guillaume and {Daues}, Greg and {Dawson}, William and {Delgado}, Francisco and {Dellapenna}, Alfred and {de Peyster}, Robert and {de Val-Borro}, Miguel and {Digel}, Seth W. and {Doherty}, Peter and {Dubois}, Richard and {Dubois-Felsmann}, Gregory P. and {Durech}, Josef and {Economou}, Frossie and {Eifler}, Tim and {Eracleous}, Michael and {Emmons}, Benjamin L. and {Fausti Neto}, Angelo and {Ferguson}, Henry and {Figueroa}, Enrique and {Fisher-Levine}, Merlin and {Focke}, Warren and {Foss}, Michael D. and {Frank}, James and {Freemon}, Michael D. and {Gangler}, Emmanuel and {Gawiser}, Eric and {Geary}, John C. and {Gee}, Perry and {Geha}, Marla and {Gessner}, Charles J.~B. and {Gibson}, Robert R. and {Gilmore}, D. Kirk and {Glanzman}, Thomas and {Glick}, William and {Goldina}, Tatiana and {Goldstein}, Daniel A. and {Goodenow}, Iain and {Graham}, Melissa L. and {Gressler}, William J. and {Gris}, Philippe and {Guy}, Leanne P. and {Guyonnet}, Augustin and {Haller}, Gunther and {Harris}, Ron and {Hascall}, Patrick A. and {Haupt}, Justine and {Hernandez}, Fabio and {Herrmann}, Sven and {Hileman}, Edward and {Hoblitt}, Joshua and {Hodgson}, John A. and {Hogan}, Craig and {Howard}, James D. and {Huang}, Dajun and {Huffer}, Michael E. and {Ingraham}, Patrick and {Innes}, Walter R. and {Jacoby}, Suzanne H. and {Jain}, Bhuvnesh and {Jammes}, Fabrice and {Jee}, M. James and {Jenness}, Tim and {Jernigan}, Garrett and {Jevremovi{\'c}}, Darko and {Johns}, Kenneth and {Johnson}, Anthony S. and {Johnson}, Margaret W.~G. and {Jones}, R. Lynne and {Juramy-Gilles}, Claire and {Juri{\'c}}, Mario and {Kalirai}, Jason S. and {Kallivayalil}, Nitya J. and {Kalmbach}, Bryce and {Kantor}, Jeffrey P. and {Karst}, Pierre and {Kasliwal}, Mansi M. and {Kelly}, Heather and {Kessler}, Richard and {Kinnison}, Veronica and {Kirkby}, David and {Knox}, Lloyd and {Kotov}, Ivan V. and {Krabbendam}, Victor L. and {Krughoff}, K. Simon and {Kub{\'a}nek}, Petr and {Kuczewski}, John and {Kulkarni}, Shri and {Ku}, John and {Kurita}, Nadine R. and {Lage}, Craig S. and {Lambert}, Ron and {Lange}, Travis and {Langton}, J. Brian and {Le Guillou}, Laurent and {Levine}, Deborah and {Liang}, Ming and {Lim}, Kian-Tat and {Lintott}, Chris J. and {Long}, Kevin E. and {Lopez}, Margaux and {Lotz}, Paul J. and {Lupton}, Robert H. and {Lust}, Nate B. and {MacArthur}, Lauren A. and {Mahabal}, Ashish and {Mandelbaum}, Rachel and {Markiewicz}, Thomas W. and {Marsh}, Darren S. and {Marshall}, Philip J. and {Marshall}, Stuart and {May}, Morgan and {McKercher}, Robert and {McQueen}, Michelle and {Meyers}, Joshua and {Migliore}, Myriam and {Miller}, Michelle and {Mills}, David J.},
        title = "{LSST: From Science Drivers to Reference Design and Anticipated Data Products}",
      journal = {\apj},
         year = 2019,
        month = mar,
       volume = {873},
       number = {2},
          eid = {111},
        pages = {111},
          doi = {10.3847/1538-4357/ab042c},
archivePrefix = {arXiv},
       eprint = {0805.2366},
 primaryClass = {astro-ph},
       adsurl = {https://ui.adsabs.harvard.edu/abs/2019ApJ...873..111I}
}

@ARTICLE{Euclid2025,
       author = {{Euclid Collaboration} and {Mellier}, Y. and {Abdurro'uf} and {Acevedo Barroso}, J.~A. and {Ach{\'u}carro}, A. and {Adamek}, J. and {Adam}, R. and {Addison}, G.~E. and {Aghanim}, N. and {Aguena}, M. and {Ajani}, V. and {Akrami}, Y. and {Al-Bahlawan}, A. and {Alavi}, A. and {Albuquerque}, I.~S. and {Alestas}, G. and {Alguero}, G. and {Allaoui}, A. and {Allen}, S.~W. and {Allevato}, V. and {Alonso-Tetilla}, A.~V. and {Altieri}, B. and {Alvarez-Candal}, A. and {Alvi}, S. and {Amara}, A. and {Amendola}, L. and {Amiaux}, J. and {Andika}, I.~T. and {Andreon}, S. and {Andrews}, A. and {Angora}, G. and {Angulo}, R.~E. and {Annibali}, F. and {Anselmi}, A. and {Anselmi}, S. and {Arcari}, S. and {Archidiacono}, M. and {Aric{\`o}}, G. and {Arnaud}, M. and {Arnouts}, S. and {Asgari}, M. and {Asorey}, J. and {Atayde}, L. and {Atek}, H. and {Atrio-Barandela}, F. and {Aubert}, M. and {Aubourg}, E. and {Auphan}, T. and {Auricchio}, N. and {Aussel}, B. and {Aussel}, H. and {Avelino}, P.~P. and {Avgoustidis}, A. and {Avila}, S. and {Awan}, S. and {Azzollini}, R. and {Baccigalupi}, C. and {Bachelet}, E. and {Bacon}, D. and {Baes}, M. and {Bagley}, M.~B. and {Bahr-Kalus}, B. and {Balaguera-Antolinez}, A. and {Balbinot}, E. and {Balcells}, M. and {Baldi}, M. and {Baldry}, I. and {Balestra}, A. and {Ballardini}, M. and {Ballester}, O. and {Balogh}, M. and {Ba{\~n}ados}, E. and {Barbier}, R. and {Bardelli}, S. and {Baron}, M. and {Barreiro}, T. and {Barrena}, R. and {Barriere}, J.-C. and {Barros}, B.~J. and {Barthelemy}, A. and {Bartolo}, N. and {Basset}, A. and {Battaglia}, P. and {Battisti}, A.~J. and {Baugh}, C.~M. and {Baumont}, L. and {Bazzanini}, L. and {Beaulieu}, J.-P. and {Beckmann}, V. and {Belikov}, A.~N. and {Bel}, J. and {Bellagamba}, F. and {Bella}, M. and {Bellini}, E. and {Benabed}, K. and {Bender}, R. and {Benevento}, G. and {Bennett}, C.~L. and {Benson}, K. and {Bergamini}, P. and {Bermejo-Climent}, J.~R. and {Bernardeau}, F. and {Bertacca}, D. and {Berthe}, M. and {Berthier}, J. and {Bethermin}, M. and {Beutler}, F. and {Bevillon}, C. and {Bhargava}, S. and {Bhatawdekar}, R. and {Bianchi}, D. and {Bisigello}, L. and {Biviano}, A. and {Blake}, R.~P. and {Blanchard}, A. and {Blazek}, J. and {Blot}, L. and {Bosco}, A. and {Bodendorf}, C. and {Boenke}, T. and {B{\"o}hringer}, H. and {Boldrini}, P. and {Bolzonella}, M. and {Bonchi}, A. and {Bonici}, M. and {Bonino}, D. and {Bonino}, L. and {Bonvin}, C. and {Bon}, W. and {Booth}, J.~T. and {Borgani}, S. and {Borlaff}, A.~S. and {Borsato}, E. and {Bose}, B. and {Botticella}, M.~T. and {Boucaud}, A. and {Bouche}, F. and {Boucher}, J.~S. and {Boutigny}, D. and {Bouvard}, T. and {Bouwens}, R. and {Bouy}, H. and {Bowler}, R.~A.~A. and {Bozza}, V. and {Bozzo}, E. and {Branchini}, E. and {Brando}, G. and {Brau-Nogue}, S. and {Brekke}, P. and {Bremer}, M.~N. and {Brescia}, M. and {Breton}, M.-A. and {Brinchmann}, J. and {Brinckmann}, T. and {Brockley-Blatt}, C. and {Brodwin}, M. and {Brouard}, L. and {Brown}, M.~L. and {Bruton}, S. and {Bucko}, J. and {Buddelmeijer}, H. and {Buenadicha}, G. and {Buitrago}, F. and {Burger}, P. and {Burigana}, C. and {Busillo}, V. and {Busonero}, D. and {Cabanac}, R. and {Cabayol-Garcia}, L. and {Cagliari}, M.~S. and {Caillat}, A. and {Caillat}, L. and {Calabrese}, M. and {Calabro}, A. and {Calderone}, G. and {Calura}, F. and {Camacho Quevedo}, B. and {Camera}, S. and {Campos}, L. and {Ca{\~n}as-Herrera}, G. and {Candini}, G.~P. and {Cantiello}, M. and {Capobianco}, V. and {Cappellaro}, E. and {Cappelluti}, N. and {Cappi}, A. and {Caputi}, K.~I. and {Cara}, C. and {Carbone}, C. and {Cardone}, V.~F. and {Carella}, E. and {Carlberg}, R.~G. and {Carle}, M. and {Carminati}, L. and {Caro}, F. and {Carrasco}, J.~M. and {Carretero}, J. and {Carrilho}, P. and {Carron Duque}, J. and {Carry}, B.},
        title = "{Euclid: I. Overview of the Euclid mission}",
      journal = {\aap},
         year = 2025,
        month = may,
       volume = {697},
          eid = {A1},
        pages = {A1},
          doi = {10.1051/0004-6361/202450810},
archivePrefix = {arXiv},
       eprint = {2405.13491},
 primaryClass = {astro-ph.CO},
       adsurl = {https://ui.adsabs.harvard.edu/abs/2025A&A...697A...1E}
}

@ARTICLE{Roman2025,
       author = {{Observations Time Allocation Committee}, Roman and {Community Survey Definition Committees}, Core},
        title = "{Roman Observations Time Allocation Committee: Final Report and Recommendations}",
      journal = {arXiv e-prints},
         year = 2025,
        month = may,
          eid = {arXiv:2505.10574},
        pages = {arXiv:2505.10574},
          doi = {10.48550/arXiv.2505.10574},
archivePrefix = {arXiv},
       eprint = {2505.10574},
 primaryClass = {astro-ph.IM},
       adsurl = {https://ui.adsabs.harvard.edu/abs/2025arXiv250510574O}
}

@ARTICLE{Malavasi2017,
       author = {{Malavasi}, N. and {Arnouts}, S. and {Vibert}, D. and {de la Torre}, S. and {Moutard}, T. and {Pichon}, C. and {Davidzon}, I. and {Kraljic}, K. and {Bolzonella}, M. and {Guzzo}, L. and {Garilli}, B. and {Scodeggio}, M. and {Granett}, B.~R. and {Abbas}, U. and {Adami}, C. and {Bottini}, D. and {Cappi}, A. and {Cucciati}, O. and {Franzetti}, P. and {Fritz}, A. and {Iovino}, A. and {Krywult}, J. and {Le Brun}, V. and {Le F{\`e}vre}, O. and {Maccagni}, D. and {Ma{\l}ek}, K. and {Marulli}, F. and {Polletta}, M. and {Pollo}, A. and {Tasca}, L. and {Tojeiro}, R. and {Vergani}, D. and {Zanichelli}, A. and {Bel}, J. and {Branchini}, E. and {Coupon}, J. and {De Lucia}, G. and {Dubois}, Y. and {Hawken}, A. and {Ilbert}, O. and {Laigle}, C. and {Moscardini}, L. and {Sousbie}, T. and {Treyer}, M. and {Zamorani}, G.},
        title = "{The VIMOS Public Extragalactic Redshift Survey (VIPERS): galaxy segregation inside filaments at z ≃ 0.7}",
      journal = {\mnras},
         year = 2017,
        month = mar,
       volume = {465},
       number = {4},
        pages = {3817-3822},
          doi = {10.1093/mnras/stw2864},
archivePrefix = {arXiv},
       eprint = {1611.07045},
 primaryClass = {astro-ph.GA},
       adsurl = {https://ui.adsabs.harvard.edu/abs/2017MNRAS.465.3817M}
}

@ARTICLE{More2015,
       author = {{More}, Surhud and {Diemer}, Benedikt and {Kravtsov}, Andrey V.},
        title = "{The Splashback Radius as a Physical Halo Boundary and the Growth of Halo Mass}",
      journal = {\apj},
         year = 2015,
        month = sep,
       volume = {810},
       number = {1},
          eid = {36},
        pages = {36},
          doi = {10.1088/0004-637X/810/1/36},
archivePrefix = {arXiv},
       eprint = {1504.05591},
 primaryClass = {astro-ph.CO},
       adsurl = {https://ui.adsabs.harvard.edu/abs/2015ApJ...810...36M}
}

@ARTICLE{Planck2018,
       author = {{Planck Collaboration} and {Aghanim}, N. and {Akrami}, Y. and {Ashdown}, M. and {Aumont}, J. and {Baccigalupi}, C. and {Ballardini}, M. and {Banday}, A.~J. and {Barreiro}, R.~B. and {Bartolo}, N. and {Basak}, S. and {Battye}, R. and {Benabed}, K. and {Bernard}, J.-P. and {Bersanelli}, M. and {Bielewicz}, P. and {Bock}, J.~J. and {Bond}, J.~R. and {Borrill}, J. and {Bouchet}, F.~R. and {Boulanger}, F. and {Bucher}, M. and {Burigana}, C. and {Butler}, R.~C. and {Calabrese}, E. and {Cardoso}, J.-F. and {Carron}, J. and {Challinor}, A. and {Chiang}, H.~C. and {Chluba}, J. and {Colombo}, L.~P.~L. and {Combet}, C. and {Contreras}, D. and {Crill}, B.~P. and {Cuttaia}, F. and {de Bernardis}, P. and {de Zotti}, G. and {Delabrouille}, J. and {Delouis}, J.-M. and {Di Valentino}, E. and {Diego}, J.~M. and {Dor{\'e}}, O. and {Douspis}, M. and {Ducout}, A. and {Dupac}, X. and {Dusini}, S. and {Efstathiou}, G. and {Elsner}, F. and {En{\ss}lin}, T.~A. and {Eriksen}, H.~K. and {Fantaye}, Y. and {Farhang}, M. and {Fergusson}, J. and {Fernandez-Cobos}, R. and {Finelli}, F. and {Forastieri}, F. and {Frailis}, M. and {Fraisse}, A.~A. and {Franceschi}, E. and {Frolov}, A. and {Galeotta}, S. and {Galli}, S. and {Ganga}, K. and {G{\'e}nova-Santos}, R.~T. and {Gerbino}, M. and {Ghosh}, T. and {Gonz{\'a}lez-Nuevo}, J. and {G{\'o}rski}, K.~M. and {Gratton}, S. and {Gruppuso}, A. and {Gudmundsson}, J.~E. and {Hamann}, J. and {Handley}, W. and {Hansen}, F.~K. and {Herranz}, D. and {Hildebrandt}, S.~R. and {Hivon}, E. and {Huang}, Z. and {Jaffe}, A.~H. and {Jones}, W.~C. and {Karakci}, A. and {Keih{\"a}nen}, E. and {Keskitalo}, R. and {Kiiveri}, K. and {Kim}, J. and {Kisner}, T.~S. and {Knox}, L. and {Krachmalnicoff}, N. and {Kunz}, M. and {Kurki-Suonio}, H. and {Lagache}, G. and {Lamarre}, J.-M. and {Lasenby}, A. and {Lattanzi}, M. and {Lawrence}, C.~R. and {Le Jeune}, M. and {Lemos}, P. and {Lesgourgues}, J. and {Levrier}, F. and {Lewis}, A. and {Liguori}, M. and {Lilje}, P.~B. and {Lilley}, M. and {Lindholm}, V. and {L{\'o}pez-Caniego}, M. and {Lubin}, P.~M. and {Ma}, Y.-Z. and {Mac{\'\i}as-P{\'e}rez}, J.~F. and {Maggio}, G. and {Maino}, D. and {Mandolesi}, N. and {Mangilli}, A. and {Marcos-Caballero}, A. and {Maris}, M. and {Martin}, P.~G. and {Martinelli}, M. and {Mart{\'\i}nez-Gonz{\'a}lez}, E. and {Matarrese}, S. and {Mauri}, N. and {McEwen}, J.~D. and {Meinhold}, P.~R. and {Melchiorri}, A. and {Mennella}, A. and {Migliaccio}, M. and {Millea}, M. and {Mitra}, S. and {Miville-Desch{\^e}nes}, M.-A. and {Molinari}, D. and {Montier}, L. and {Morgante}, G. and {Moss}, A. and {Natoli}, P. and {N{\o}rgaard-Nielsen}, H.~U. and {Pagano}, L. and {Paoletti}, D. and {Partridge}, B. and {Patanchon}, G. and {Peiris}, H.~V. and {Perrotta}, F. and {Pettorino}, V. and {Piacentini}, F. and {Polastri}, L. and {Polenta}, G. and {Puget}, J.-L. and {Rachen}, J.~P. and {Reinecke}, M. and {Remazeilles}, M. and {Renzi}, A. and {Rocha}, G. and {Rosset}, C. and {Roudier}, G. and {Rubi{\~n}o-Mart{\'\i}n}, J.~A. and {Ruiz-Granados}, B. and {Salvati}, L. and {Sandri}, M. and {Savelainen}, M. and {Scott}, D. and {Shellard}, E.~P.~S. and {Sirignano}, C. and {Sirri}, G. and {Spencer}, L.~D. and {Sunyaev}, R. and {Suur-Uski}, A.-S. and {Tauber}, J.~A. and {Tavagnacco}, D. and {Tenti}, M. and {Toffolatti}, L. and {Tomasi}, M. and {Trombetti}, T. and {Valenziano}, L. and {Valiviita}, J. and {Van Tent}, B. and {Vibert}, L. and {Vielva}, P. and {Villa}, F. and {Vittorio}, N. and {Wandelt}, B.~D. and {Wehus}, I.~K. and {White}, M. and {White}, S.~D.~M. and {Zacchei}, A. and {Zonca}, A.},
        title = "{Planck 2018 results. VI. Cosmological parameters}",
      journal = {\aap},
         year = 2020,
        month = sep,
       volume = {641},
          eid = {A6},
        pages = {A6},
          doi = {10.1051/0004-6361/201833910},
archivePrefix = {arXiv},
       eprint = {1807.06209},
 primaryClass = {astro-ph.CO},
       adsurl = {https://ui.adsabs.harvard.edu/abs/2020A&A...641A...6P}
}

@ARTICLE{Takada2014,
       author = {{Takada}, Masahiro and {Ellis}, Richard S. and {Chiba}, Masashi and {Greene}, Jenny E. and {Aihara}, Hiroaki and {Arimoto}, Nobuo and {Bundy}, Kevin and {Cohen}, Judith and {Dor{\'e}}, Olivier and {Graves}, Genevieve and {Gunn}, James E. and {Heckman}, Timothy and {Hirata}, Christopher M. and {Ho}, Paul and {Kneib}, Jean-Paul and {Le F{\`e}vre}, Olivier and {Lin}, Lihwai and {More}, Surhud and {Murayama}, Hitoshi and {Nagao}, Tohru and {Ouchi}, Masami and {Seiffert}, Michael and {Silverman}, John D. and {Sodr{\'e}}, Laerte and {Spergel}, David N. and {Strauss}, Michael A. and {Sugai}, Hajime and {Suto}, Yasushi and {Takami}, Hideki and {Wyse}, Rosemary},
        title = "{Extragalactic science, cosmology, and Galactic archaeology with the Subaru Prime Focus Spectrograph}",
      journal = {\pasj},
         year = 2014,
        month = feb,
       volume = {66},
       number = {1},
          eid = {R1},
        pages = {R1},
          doi = {10.1093/pasj/pst019},
archivePrefix = {arXiv},
       eprint = {1206.0737},
 primaryClass = {astro-ph.CO},
       adsurl = {https://ui.adsabs.harvard.edu/abs/2014PASJ...66R...1T}
}

@ARTICLEG{GaneshaiahVeena2019,
       author = {{Ganeshaiah Veena}, Punyakoti and {Cautun}, Marius and {Tempel}, Elmo and {van de Weygaert}, Rien and {Frenk}, Carlos S.},
        title = "{The Cosmic Ballet II: spin alignment of galaxies and haloes with large-scale filaments in the EAGLE simulation}",
      journal = {\mnras},
         year = 2019,
        month = aug,
       volume = {487},
       number = {2},
        pages = {1607-1625},
          doi = {10.1093/mnras/stz1343},
archivePrefix = {arXiv},
       eprint = {1903.06716},
 primaryClass = {astro-ph.CO},
       adsurl = {https://ui.adsabs.harvard.edu/abs/2019MNRAS.487.1607G}
}

@ARTICLE{Temple2014,
       author = {{Tempel}, E. and {Stoica}, R.~S. and {Mart{\'\i}nez}, V.~J. and {Liivam{\"a}gi}, L.~J. and {Castellan}, G. and {Saar}, E.},
        title = "{Detecting filamentary pattern in the cosmic web: a catalogue of filaments for the SDSS}",
      journal = {\mnras},
         year = 2014,
        month = mar,
       volume = {438},
       number = {4},
        pages = {3465-3482},
          doi = {10.1093/mnras/stt2454},
archivePrefix = {arXiv},
       eprint = {1308.2533},
 primaryClass = {astro-ph.CO},
       adsurl = {https://ui.adsabs.harvard.edu/abs/2014MNRAS.438.3465T}
}

@ARTICLE{Zeldovich1970,
       author = {{Zel'dovich}, Ya. B.},
        title = "{Gravitational instability: An approximate theory for large density perturbations.}",
      journal = {\aap},
         year = 1970,
        month = mar,
       volume = {5},
        pages = {84-89},
       adsurl = {https://ui.adsabs.harvard.edu/abs/1970A&A.....5...84Z}
}

@ARTICLE{Diemer2014,
       author = {{Diemer}, Benedikt and {Kravtsov}, Andrey V.},
        title = "{Dependence of the Outer Density Profiles of Halos on Their Mass Accretion Rate}",
      journal = {\apj},
         year = 2014,
        month = jul,
       volume = {789},
       number = {1},
          eid = {1},
        pages = {1},
          doi = {10.1088/0004-637X/789/1/1},
archivePrefix = {arXiv},
       eprint = {1401.1216},
 primaryClass = {astro-ph.CO},
       adsurl = {https://ui.adsabs.harvard.edu/abs/2014ApJ...789....1D}
}

@ARTICLE{Adhikari2014,
       author = {{Adhikari}, Susmita and {Dalal}, Neal and {Chamberlain}, Robert T.},
        title = "{Splashback in accreting dark matter halos}",
      journal = {\jcap},
         year = 2014,
        month = nov,
       volume = {2014},
       number = {11},
        pages = {019-019},
          doi = {10.1088/1475-7516/2014/11/019},
archivePrefix = {arXiv},
       eprint = {1409.4482},
 primaryClass = {astro-ph.CO},
       adsurl = {https://ui.adsabs.harvard.edu/abs/2014JCAP...11..019A}
}

@ARTICLE{Singh2026,
       author = {{Singh}, Ankit and {Pearce}, Frazer and {Gray}, Meghan and {Yepes}, Gustavo},
        title = "{Enabling cosmic web analysis at gigaparsec scales: a multi block approach for DisPerSE}",
      journal = {\mnras},
         year = 2026,
        month = aug,
       volume = {550},
       number = {4},
          eid = {stag1323},
        pages = {stag1323},
          doi = {10.1093/mnras/stag1323},
archivePrefix = {arXiv},
       eprint = {2607.14785},
 primaryClass = {astro-ph.GA},
       adsurl = {https://ui.adsabs.harvard.edu/abs/2026MNRAS.550g1323S}
}

@ARTICLE{GalarragaEspinosa2026,
       author = {{Gal{\'a}rraga-Espinosa}, Daniela and {Nagai}, Daisuke and {Medlock}, Isabel and {Langer}, Mathieu and {Aghanim}, Nabila and {Nagamine}, Kentaro},
        title = "{Linear gas mass density: a unifying descriptor of Cosmic Filaments}",
      journal = {arXiv e-prints},
         year = 2026,
        month = oct,
          eid = {arXiv:2610.26306},
        pages = {arXiv:2610.26306},
archivePrefix = {arXiv},
       eprint = {2610.26306},
 primaryClass = {astro-ph.CO},
       adsurl = {https://ui.adsabs.harvard.edu/abs/2026arXiv261026306G}
}

@ARTICLE{4MOST,
       author = {{de Jong}, R.~S. and {Agertz}, O. and {Berbel}, A.~A. and {Aird}, J. and {Alexander}, D.~A. and {Amarsi}, A. and {Anders}, F. and {Andrae}, R. and {Ansarinejad}, B. and {Ansorge}, W. and {Antilogus}, P. and {Anwand-Heerwart}, H. and {Arentsen}, A. and {Arnadottir}, A. and {Asplund}, M. and {Auger}, M. and {Azais}, N. and {Baade}, D. and {Baker}, G. and {Baker}, S. and {Balbinot}, E. and {Baldry}, I.~K. and {Banerji}, M. and {Barden}, S. and {Barklem}, P. and {Barth{\'e}l{\'e}my-Mazot}, E. and {Battistini}, C. and {Bauer}, S. and {Bell}, C.~P.~M. and {Bellido-Tirado}, O. and {Bellstedt}, S. and {Belokurov}, V. and {Bensby}, T. and {Bergemann}, M. and {Bestenlehner}, J.~M. and {Bielby}, R. and {Bilicki}, M. and {Blake}, C. and {Bland-Hawthorn}, J. and {Boeche}, C. and {Boland}, W. and {Boller}, T. and {Bongard}, S. and {Bongiorno}, A. and {Bonifacio}, P. and {Boudon}, D. and {Brooks}, D. and {Brown}, M.~J.~I. and {Brown}, R. and {Br{\"u}ggen}, M. and {Brynnel}, J. and {Brzeski}, J. and {Buchert}, T. and {Buschkamp}, P. and {Caffau}, E. and {Caillier}, P. and {Carrick}, J. and {Casagrande}, L. and {Case}, S. and {Casey}, A. and {Cesarini}, I. and {Cescutti}, G. and {Chapuis}, D. and {Chiappini}, C. and {Childress}, M. and {Christlieb}, N. and {Church}, R. and {Cioni}, M.-R.~L. and {Cluver}, M. and {Colless}, M. and {Collett}, T. and {Comparat}, J. and {Cooper}, A. and {Couch}, W. and {Courbin}, F. and {Croom}, S. and {Croton}, D. and {Daguis{\'e}}, E. and {Dalton}, G. and {Davies}, L.~J.~M. and {Davis}, T. and {de Laverny}, P. and {Deason}, A. and {Dionies}, F. and {Disseau}, K. and {Doel}, P. and {D{\"o}scher}, D. and {Driver}, S.~P. and {Dwelly}, T. and {Eckert}, D. and {Edge}, A. and {Edvardsson}, B. and {Youssoufi}, D.~E. and {Elhaddad}, A. and {Enke}, H. and {Erfanianfar}, G. and {Farrell}, T. and {Fechner}, T. and {Feiz}, C. and {Feltzing}, S. and {Ferreras}, I. and {Feuerstein}, D. and {Feuillet}, D. and {Finoguenov}, A. and {Ford}, D. and {Fotopoulou}, S. and {Fouesneau}, M. and {Frenk}, C. and {Frey}, S. and {Gaessler}, W. and {Geier}, S. and {Gentile Fusillo}, N. and {Gerhard}, O. and {Giannantonio}, T. and {Giannone}, D. and {Gibson}, B. and {Gillingham}, P. and {Gonz{\'a}lez-Fern{\'a}ndez}, C. and {Gonzalez-Solares}, E. and {Gottloeber}, S. and {Gould}, A. and {Grebel}, E.~K. and {Gueguen}, A. and {Guiglion}, G. and {Haehnelt}, M. and {Hahn}, T. and {Hansen}, C.~J. and {Hartman}, H. and {Hauptner}, K. and {Hawkins}, K. and {Haynes}, D. and {Haynes}, R. and {Heiter}, U. and {Helmi}, A. and {Aguayo}, C.~H. and {Hewett}, P. and {Hinton}, S. and {Hobbs}, D. and {Hoenig}, S. and {Hofman}, D. and {Hook}, I. and {Hopgood}, J. and {Hopkins}, A. and {Hourihane}, A. and {Howes}, L. and {Howlett}, C. and {Huet}, T. and {Irwin}, M. and {Iwert}, O. and {Jablonka}, P. and {Jahn}, T. and {Jahnke}, K. and {Jarno}, A. and {Jin}, S. and {Jofre}, P. and {Johl}, D. and {Jones}, D. and {J{\"o}nsson}, H. and {Jordan}, C. and {Karovicova}, I. and {Khalatyan}, A. and {Kelz}, A. and {Kennicutt}, R. and {King}, D. and {Kitaura}, F. and {Klar}, J. and {Klauser}, U. and {Kneib}, J.-P. and {Koch}, A. and {Koposov}, S. and {Kordopatis}, G. and {Korn}, A. and {Kosmalski}, J. and {Kotak}, R. and {Kovalev}, M. and {Kreckel}, K. and {Kripak}, Y. and {Krumpe}, M. and {Kuijken}, K. and {Kunder}, A. and {Kushniruk}, I. and {Lam}, M.~I. and {Lamer}, G. and {Laurent}, F. and {Lawrence}, J. and {Lehmitz}, M. and {Lemasle}, B. and {Lewis}, J. and {Li}, B. and {Lidman}, C. and {Lind}, K. and {Liske}, J. and {Lizon}, J.-L. and {Loveday}, J. and {Ludwig}, H.-G. and {McDermid}, R.~M. and {Maguire}, K. and {Mainieri}, V. and {Mali}, S. and {Mandel}, H.},
        title = "{4MOST: Project overview and information for the First Call for Proposals}",
      journal = {The Messenger},
         year = 2019,
        month = mar,
       volume = {175},
        pages = {3-11},
          doi = {10.18727/0722-6691/5117},
archivePrefix = {arXiv},
       eprint = {1903.02464},
 primaryClass = {astro-ph.IM},
       adsurl = {https://ui.adsabs.harvard.edu/abs/2019Msngr.175....3D}
}

@ARTICLE{Zakharova2023,
       author = {{Zakharova}, Daria and {Vulcani}, Benedetta and {De Lucia}, Gabriella and {Xie}, Lizhi and {Hirschmann}, Michaela and {Fontanot}, Fabio},
        title = "{The filament determination depends on the tracer: comparing filaments based on dark matter particles and galaxies in the GAEA semi-analytical model}",
      journal = {\mnras},
         year = 2023,
        month = nov,
       volume = {525},
       number = {3},
        pages = {4079-4092},
          doi = {10.1093/mnras/stad2562},
archivePrefix = {arXiv},
       eprint = {2307.05240},
 primaryClass = {astro-ph.GA},
       adsurl = {https://ui.adsabs.harvard.edu/abs/2023MNRAS.525.4079Z}
}

@ARTICLE{Cadiou2020,
       author = {{Cadiou}, C. and {Pichon}, C. and {Codis}, S. and {Musso}, M. and {Pogosyan}, D. and {Dubois}, Y. and {Cardoso}, J.-F. and {Prunet}, S.},
        title = "{When do cosmic peaks, filaments, or walls merge? A theory of critical events in a multiscale landscape}",
      journal = {\mnras},
         year = 2020,
        month = aug,
       volume = {496},
       number = {4},
        pages = {4787-4821},
          doi = {10.1093/mnras/staa1853},
archivePrefix = {arXiv},
       eprint = {2003.04413},
 primaryClass = {astro-ph.CO},
       adsurl = {https://ui.adsabs.harvard.edu/abs/2020MNRAS.496.4787C}
}

@ARTICLE{Mandelker2018,
       author = {{Mandelker}, Nir and {van Dokkum}, Pieter G. and {Brodie}, Jean P. and {van den Bosch}, Frank C. and {Ceverino}, Daniel},
        title = "{Cold Filamentary Accretion and the Formation of Metal-poor Globular Clusters and Halo Stars}",
      journal = {\apj},
         year = 2018,
        month = jul,
       volume = {861},
       number = {2},
          eid = {148},
        pages = {148},
          doi = {10.3847/1538-4357/aaca98},
archivePrefix = {arXiv},
       eprint = {1711.09108},
 primaryClass = {astro-ph.GA},
       adsurl = {https://ui.adsabs.harvard.edu/abs/2018ApJ...861..148M}
}

@ARTICLE{Ho2018,
       author = {{Ho}, Alex and {Gronke}, Max and {Falck}, Bridget and {Mota}, David F.},
        title = "{Probing modified gravity in cosmic filaments}",
      journal = {\aap},
         year = 2018,
        month = nov,
       volume = {619},
          eid = {A122},
        pages = {A122},
          doi = {10.1051/0004-6361/201833899},
archivePrefix = {arXiv},
       eprint = {1807.07287},
 primaryClass = {astro-ph.CO},
       adsurl = {https://scixplorer.org/abs/2018A&A...619A.122H}
}

@ARTICLE{Kuchner2022,
       author = {{Kuchner}, Ulrike and {Haggar}, Roan and {Arag{\'o}n-Salamanca}, Alfonso and {Pearce}, Frazer R. and {Gray}, Meghan E. and {Rost}, Agust{\'\i}n and {Cui}, Weiguang and {Knebe}, Alexander and {Yepes}, Gustavo},
        title = "{An inventory of galaxies in cosmic filaments feeding galaxy clusters: galaxy groups, backsplash galaxies, and pristine galaxies}",
      journal = {\mnras},
         year = 2022,
        month = feb,
       volume = {510},
       number = {1},
        pages = {581-592},
          doi = {10.1093/mnras/stab3419},
archivePrefix = {arXiv},
       eprint = {2111.11467},
 primaryClass = {astro-ph.GA},
       adsurl = {https://scixplorer.org/abs/2022MNRAS.510..581K}
}

@ARTICLE{Cornwell2023,
       author = {{Cornwell}, Daniel J. and {Arag{\'o}n-Salamanca}, Alfonso and {Kuchner}, Ulrike and {Gray}, Meghan E. and {Pearce}, Frazer R. and {Knebe}, Alexander},
        title = "{The probability of identifying the cosmic web environment of galaxies around clusters motivated by the Weave Wide Field Cluster Survey}",
      journal = {\mnras},
         year = 2023,
        month = sep,
       volume = {524},
       number = {2},
        pages = {2148-2160},
          doi = {10.1093/mnras/stad1949},
archivePrefix = {arXiv},
       eprint = {2306.13392},
 primaryClass = {astro-ph.GA},
       adsurl = {https://scixplorer.org/abs/2023MNRAS.524.2148C}
}

@ARTICLE{Garrison2021,
       author = {{Garrison}, Lehman H. and {Eisenstein}, Daniel J. and {Ferrer}, Douglas and {Maksimova}, Nina A. and {Pinto}, Philip A.},
        title = "{The ABACUS cosmological N-body code}",
      journal = {\mnras},
         year = 2021,
        month = nov,
       volume = {508},
       number = {1},
        pages = {575-596},
          doi = {10.1093/mnras/stab2482},
archivePrefix = {arXiv},
       eprint = {2110.11392},
 primaryClass = {astro-ph.CO},
       adsurl = {https://scixplorer.org/abs/2021MNRAS.508..575G}
}


\end{document}